\documentclass[11pt,a4paper]{article}
\usepackage[margin=27mm]{geometry}
\usepackage[T1]{fontenc}
\usepackage{lmodern}
\usepackage[utf8]{inputenc}
\usepackage[english]{babel}
\usepackage{csquotes}
\usepackage{amsmath,amssymb,amsthm,mathtools,graphicx,booktabs,subcaption,microtype,setspace}
\usepackage{cite}
\usepackage[hidelinks,pdftitle={Stochastic Ermakov--Pinney Representations and Geometric Invariants in Levy-Driven Scalar Field Theory},pdfauthor={Ernesto Cervantes López}]{hyperref}
\newtheorem{theorem}{Theorem}
\newtheorem{proposition}{Proposition}
\newcommand{\E}{\mathbb E}
\newcommand{\Id}{\mathrm{Id}}
\newcommand{\R}{\mathbb R}
\newcommand{\fig}[3]{\begin{figure}[htbp]\centering\includegraphics[width=.76\linewidth]{figures/#1.pdf}\caption{#2}\label{#3}\end{figure}}
\title{Stochastic Ermakov--Pinney Representations and Geometric Invariants in Lévy-Driven Scalar Field Theory}
\author{Ernesto Cervantes López$^{1}$\\[3pt]
\small $^{1}$General Directorate of Integration Analysis and Research\\
\small National Institute of Statistics and Geography\\
\small Aguascalientes, Mexico\\
\small Corresponding author: \href{mailto:cer.ern@gmail.com}{cer.ern@gmail.com}\\
\small ORCID: \href{https://orcid.org/0000-0002-9908-5934}{0000-0002-9908-5934}}
\date{}
\begin{document}
\maketitle
\begin{abstract}
We develop a framework for stochastic Ermakov--Pinney representations and generalized conservation laws in Lévy-driven scalar fields. The stochastic auxiliary function is constructed from a linear oscillator fundamental matrix with synchronized parametric perturbations. Preservation of the stochastic Wronskian ensures auxiliary positivity and exact pathwise conservation without moment conditions on the driver. Modal conservation extends to collective spectral invariants. For homogeneous parametric forcing and reference-energy normalization, a pathwise momentum change yields mode-uniform two-sided coercivity and a uniform spectral-tail estimate without finite-moment assumptions. Complementary mechanisms involve compensated martingales for finite-variance additive forcing and fractional observables for symmetric stable processes. Geometrically compatible Marcus dynamics conserve the invariant exactly while exhibiting fractional angular diffusion, increasing angular entropy and selective intermodal coherence. An arithmetic resonance condition identifies Fourier modes protected from common stochastic forcing. A Lie--Poisson realization identifies the auxiliary determinant as a Casimir; a diagonal symplectic action classifies the joint physical and auxiliary orbits by the Ermakov invariant. The total momentum-map determinant equals the auxiliary Casimir plus twice the Ermakov invariant, and regular momentum levels admit an explicit symplectic quotient. A stochastic Lax representation identifies the total momentum spectrum with the Ermakov invariant and extends blockwise to finite spectral truncations. A projective reduction yields a pathwise Riccati superposition rule. Numerical experiments illustrate these mechanisms and conditioning limitations under extreme fluctuations.
\end{abstract}
\par
\section{Introduction}
The mathematical description of conservation laws in time-dependent dynamical systems is a fundamental problem in mathematical physics. The Ermakov--Pinney equation connects nonlinear auxiliary equations, quadratic invariants and canonical transformations. Classical work by Ermakov~\cite{ermakov2008}, the representation of Pinney~\cite{pinney1950}, and the invariant formulations of Lewis~\cite{lewis1967} and Lewis and Riesenfeld~\cite{lewis1969} provide a systematic approach to nonautonomous oscillators. Unlike conventional energy conservation, Ermakov conservation does not require a time-independent Hamiltonian.

Stochastic perturbations introduce continuous fluctuations, jumps and changes in phase-space geometry. Previous investigations examined multiplicative noise and synchronized perturbations \cite{cervantes2014}, additive noise \cite{cervantes2015}, and their simultaneous action \cite{cervantes2016}. Stochastic bounds under Lévy forcing were considered by Cervantes-López and Méndez-Segura~\cite{cervantes2024}. Thus neither synchronized noise cancellation nor the introduction of Lévy processes is claimed here as an entirely new phenomenon.

Lévy processes encompass Brownian motion, compound Poisson processes and stable processes \cite{applebaum2009,sato1999,bertoin1996}. Canonical stochastic integration preserves geometric chain rules across jumps \cite{marcus1981,kurtz1995}, while stochastic Hamiltonian theory provides a framework for geometric conservation \cite{lazaro2008}. Lie-system formulations of Ermakov invariants and Riccati superposition in deterministic dynamics are developed in \cite{carinena2008}. The present work combines these established structures with synchronized Lévy-driven modal dynamics and spectral scalar field analysis. The geometric constructions below are finite-dimensional unless an explicit spectral summability argument is supplied. The central result of this work is a constructive stochastic auxiliary representation based on a fundamental matrix, supplemented by a pathwise uniform energy estimate for the homogeneous field, compensated and fractional conservation mechanisms, and an analysis of angular mixing.

The distinction between pathwise conservation and statistical compensation is essential: the former preserves a random trajectory's invariant, whereas the latter removes a predictable drift. Moreover, exact radial conservation need not preserve angular coherence. We develop these distinctions for linear spectrally decoupled fields; nonlinear interactions and physical realizations remain outside the established results.
\section{Mathematical framework}\label{sec:framework}
Consider a real scalar field on a bounded open domain $\Omega\subset\R^d$ with homogeneous Dirichlet boundary conditions. In natural units the action is
\begin{equation}S=\int_0^T\int_\Omega \tfrac12(\phi_t^2-|\nabla\phi|^2-m^2(t)\phi^2)\,dx\,dt.\end{equation}
Its Euler--Lagrange equation and Hamiltonian are
\begin{equation}\phi_{tt}-\Delta\phi+m^2(t)\phi=0,\end{equation}
\begin{equation}H=\tfrac12\int_\Omega(\pi^2+|\nabla\phi|^2+m^2(t)\phi^2)\,dx,\quad \pi=\phi_t.\end{equation}
The positive Dirichlet Laplacian $A=-\Delta$ has an orthonormal eigenbasis in $L^2(\Omega)$:
\begin{equation}Ae_n=\lambda_ne_n.\end{equation}
The spectral expansion reads
\begin{equation}\phi=\sum_n q_ne_n,\qquad \pi=\sum_n p_ne_n.\end{equation}
Each free mode satisfies
\begin{equation}\ddot q_n+\omega_n^2q_n=0,\qquad \omega_n^2=\lambda_n+m^2(t).\end{equation}
The positive auxiliary function solves
\begin{equation}\ddot\rho_n+\omega_n^2\rho_n=\kappa_n/\rho_n^3,\qquad \kappa_n>0.\label{eq:pinney}\end{equation}
Define canonical coordinates
\begin{equation}Q_n=q_n/\rho_n,\qquad P_n=\rho_np_n-\dot\rho_nq_n.\end{equation}
Their equations are
\begin{equation}\dot Q_n=P_n/\rho_n^2,\qquad \dot P_n=-\kappa_nQ_n/\rho_n^2.\end{equation}
The quadratic invariant is
\begin{equation}I_n=\tfrac12(P_n^2+\kappa_nQ_n^2).\label{eq:I}\end{equation}
Direct differentiation gives
\begin{equation}\dot I_n=P_n\dot P_n+\kappa_nQ_n\dot Q_n=0.\end{equation}
Let $L$ be a real Lévy process adapted to a filtration satisfying the usual conditions, with increments independent of the past. Its characteristic exponent is
\begin{equation}\Psi(u)=ibu-\tfrac12au^2+\int_{\R\setminus\{0\}}(e^{iuz}-1-iuz\mathbf1_{|z|<1})\nu(dz),\end{equation}
where $\int(1\wedge z^2)\nu(dz)<\infty$ and
\begin{equation}\E e^{iuL_t}=e^{t\Psi(u)}.\end{equation}
For symmetric stable forcing,
\begin{equation}\Psi_\alpha(u)=-D_\alpha|u|^\alpha,\quad 0<\alpha<2,\quad D_\alpha>0.\end{equation}
Finite variance and infinite variance require different statistical descriptions. The Lévy--Itô decomposition and stochastic product rule used below follow standard semimartingale theory \cite{applebaum2009,protter2005}.

\subsection{Canonical scaling and the distinction between energy and invariance}
The canonical nature of the deterministic scaling can be established at each fixed time without invoking an autonomous Hamiltonian. In the following calculations the mode index is suppressed. Set $J=\left(\begin{smallmatrix}0&1\\-1&0\end{smallmatrix}\right)$. The transformation from $(q,p)$ to $(Q,P)$ has matrix
\begin{equation}
T=\begin{pmatrix}\rho^{-1}&0\\-\dot\rho&\rho\end{pmatrix},\qquad T^{\mathsf T}JT=J.
\end{equation}
Its determinant is unity, so it preserves the canonical area form. A generating function of the second kind is
\begin{equation}
S(q,P,t)=\frac{qP}{\rho(t)}+\frac{\dot\rho(t)}{2\rho(t)}q^2.
\end{equation}
Indeed, $Q=\partial_P S$ and $p=\partial_q S$. Substituting these relations into the original oscillator Hamiltonian and adding $\partial_t S$ gives
\begin{align}
H_{\mathrm{new}}&=\frac{P^2}{2\rho^2}+\frac12(\rho\ddot\rho+\omega^2\rho^2)Q^2\\
&=\frac{P^2+\kappa Q^2}{2\rho^2}.
\end{align}
The cancellation of the mixed term is a consequence of the time-dependent generating function. The second equality uses the auxiliary equation and is not valid for an arbitrary scaling. The transformed Hamiltonian is a time-dependent multiple of a fixed quadratic form, and hence its Poisson bracket with that form vanishes. This gives an alternative deterministic derivation of conservation.

The physical Hamiltonian $H=(p^2+\omega^2q^2)/2$ obeys $\dot H=\tfrac12(\omega^2)'q^2$ whenever the frequency is differentiable. Thus a conserved Ermakov functional does not imply a conserved physical energy. In the special case of constant positive frequency, the choice $\kappa=1$, $\rho=\omega^{-1/2}$ yields $I=H/\omega$. This identity provides a useful normalization check but does not extend to arbitrary time-dependent frequencies.

\subsection{Lévy decomposition and stochastic conventions}
With the truncation convention used above, the Lévy--Itô decomposition reads \cite{applebaum2009,sato1999}
\begin{equation}
L_t=bt+\sqrt a\,W_t+\int_0^t\int_{|z|<1}z\,\widetilde N(ds,dz)+\int_0^t\int_{|z|\ge1}z\,N(ds,dz).
\end{equation}
Here $N$ is the Poisson random measure of jumps, $\widetilde N$ is its compensated version on the small-jump region, and $W$ is a standard Brownian motion. The quadratic variation is
\begin{equation}
[L]_t=at+\sum_{0<s\le t}(\Delta L_s)^2.
\end{equation}
The sum is finite almost surely on compact time intervals, although its expectation may be infinite. This distinction is crucial: a pathwise algebraic identity may remain meaningful even when an expected quadratic invariant does not exist. In the finite-variance case the mean rate is $b+\int_{|z|\ge1}z\nu(dz)$ and the variance rate is $a+\int z^2\nu(dz)$. Centering refers to the former, not merely to setting the drift parameter $b$ to zero.

For an Itô jump equation the state increment at a jump is the coefficient evaluated at the left limit multiplied by the jump size. For a Marcus equation the jump is instead obtained by following the deterministic flow of the noise vector field for a parameter interval equal to the jump size. These two rules agree for the nilpotent shear considered below but not for a rotational vector field. The distinction persists for Brownian forcing through the continuous canonical correction. Throughout the analysis, stochastic integrals are understood relative to the specified filtration, with deterministic coefficients unless explicitly stated otherwise. Initial states are finite and $\mathcal F_0$-measurable; deterministic initial states are explicitly assumed where needed. For Itô equations coefficients multiplying $dL_t$ are evaluated predictably (at left limits for càdlàg states).

\section{Stochastic Ermakov--Pinney representation}
\subsection{Synchronized parametric dynamics}
Take $\kappa_n>0$ and deterministic continuous, locally bounded coefficients $\omega_n^2,c_n$. Consider the Itô system
\begin{equation}\begin{aligned}dq_n&=p_n\,dt,\\dp_n&=-\omega_n^2q_n\,dt-c_n(t)q_n\,dL_t.\end{aligned}\label{eq:physical}\end{equation}
The auxiliary system is driven by the same realization:
\begin{equation}\begin{aligned}d\rho_n&=\eta_n\,dt,\\d\eta_n&=(-\omega_n^2\rho_n+\kappa_n/\rho_n^3)dt-c_n(t)\rho_n\,dL_t.\end{aligned}\label{eq:aux}\end{equation}
Define
\begin{equation}W_n=\rho_np_n-\eta_nq_n,\qquad Q_n=q_n/\rho_n.\end{equation}
The position variables are continuous and of finite variation, so their quadratic covariations vanish. The product rule cancels the common stochastic contributions and gives
\begin{equation}dW_n=-\kappa_nQ_n\rho_n^{-2}dt,\qquad dQ_n=W_n\rho_n^{-2}dt.\label{eq:cancel}\end{equation}
\begin{theorem}[Synchronized parametric Ermakov conservation]\label{thm:param}
Suppose \eqref{eq:physical} and \eqref{eq:aux} admit solutions on a common interval with $\rho_n>0$. Then the functional
\begin{equation}I_n=\tfrac12[(\rho_np_n-\eta_nq_n)^2+\kappa_nq_n^2/\rho_n^2]\end{equation}
is conserved pathwise without moment assumptions on $L$.
\end{theorem}
\begin{proof}By \eqref{eq:cancel},
\begin{equation}dI_n=W_n\,dW_n+\kappa_nQ_n\,dQ_n=0.\end{equation}
Hence simultaneously for all times in the interval,
\begin{equation}I_n(t)=I_n(0)\quad\text{almost surely}.\end{equation}
\end{proof}
\subsection{Constructive stochastic Pinney representation}
Let the fundamental matrix be
\begin{equation}F_n=\begin{pmatrix}u_n&v_n\\r_n&s_n\end{pmatrix}.\end{equation}
It solves
\begin{equation}dF_n=A_nF_n\,dt+C_nF_{n-}\,dL_t,\end{equation}
where
\begin{equation}A_n=\begin{pmatrix}0&1\\-\omega_n^2&0\end{pmatrix},\quad C_n=\begin{pmatrix}0&0\\-c_n&0\end{pmatrix}.\end{equation}
For deterministic continuous locally bounded coefficients the linear system has a global solution on finite intervals. The nilpotent coupling satisfies
\begin{equation}C_n^2=0,\qquad e^{zC_n}=\Id+zC_n.\end{equation}
Both the continuous Marcus correction and the jump correction vanish, so Itô and Marcus interpretations coincide here. The Wronskian $u_ns_n-v_nr_n$ is constant: the product rule gives $d(u_ns_n-v_nr_n)=u_n ds_n+s_n du_n-v_n dr_n-r_n dv_n=0$, since the covariations $[u_n,s_n]$ and $[v_n,r_n]$ vanish (the position components have continuous finite variation). Thus
\begin{equation}\det F_n(t)=\det F_n(0)\ne0.\end{equation}
For a deterministic nonsingular $F_n(0)$, choose a constant symmetric positive-definite matrix $M_n$ with
\begin{equation}\det M_n=\kappa_n/[\det F_n(0)]^2.\end{equation}
Define
\begin{equation}G_n=F_nM_nF_n^{\mathsf T}.\end{equation}
Then
\begin{equation}G_n\succ0,\qquad \det G_n=\kappa_n.\end{equation}
\begin{theorem}[Stochastic Pinney representation]\label{thm:pinney}
Under the stated coefficient assumptions, for the global linear system with deterministic nonsingular initial matrix and constant positive-definite $M_n$ satisfying the determinant constraint, the variables
\begin{equation}\rho_n=\sqrt{(G_n)_{11}},\qquad \eta_n=(G_n)_{12}/\rho_n\end{equation}
solve \eqref{eq:aux}. On each finite interval $\rho_n$ has a strictly positive path-dependent minimum.
\end{theorem}
\begin{proof}Writing $M_n=\left(\begin{smallmatrix}A&B\\B&C\end{smallmatrix}\right)$ gives
\begin{equation}\rho_n=\sqrt{Au_n^2+2Bu_nv_n+Cv_n^2}.\end{equation}
For $z=(u_n,v_n)^{\mathsf T}$ and $y=(r_n,s_n)^{\mathsf T}$, the Gram determinant identity gives
\begin{equation}(z^{\mathsf T}M_nz)(y^{\mathsf T}M_ny)-(z^{\mathsf T}M_ny)^2=\kappa_n.\end{equation}
Differentiating the continuous finite-variation square root yields $d\rho_n=\eta_n dt$. The product rule yields
\begin{equation}d\eta_n=\left[-\omega_n^2\rho_n+\frac{y^{\mathsf T}M_ny-\eta_n^2}{\rho_n}\right]dt-c_n\rho_n\,dL_t.\end{equation}
The determinant identity implies
\begin{equation}(y^{\mathsf T}M_ny-\eta_n^2)/\rho_n=\kappa_n/\rho_n^3.\end{equation}
This proves the auxiliary equation. Positivity follows from invertibility and positive definiteness; continuity gives the compact-interval minimum.
\end{proof}
The matrix is explicitly
\begin{equation}G_n=\begin{pmatrix}\rho_n^2&\rho_n\eta_n\\\rho_n\eta_n&\eta_n^2+\kappa_n/\rho_n^2\end{pmatrix}.\end{equation}
For $Y_n=(q_n,p_n)^{\mathsf T}$,
\begin{equation}I_n=\tfrac{\kappa_n}{2}Y_n^{\mathsf T}G_n^{-1}Y_n.\label{eq:metric}\end{equation}
Indeed $Y_n(t)=F_n(t)F_n(0)^{-1}Y_n(0)$, so substitution into \eqref{eq:metric} cancels the fundamental matrix. This alternative proof identifies conservation with compatible evolution of the state and auxiliary metric.

\subsection{Auxiliary matrix evolution and the nonlinear initial-value problem}
The matrix construction also gives a direct description of the stochastic evolution of the auxiliary metric. Suppressing the mode index, let $G=FMF^{\mathsf T}$, with $M$ constant. Applying the matrix product rule yields
\begin{align}
dG={}&(AG+GA^{\mathsf T})dt+(CG_-+G_-C^{\mathsf T})dL\\
&+CG_-C^{\mathsf T}d[L].
\end{align}
In particular, the quadratic variation contribution affects the lower-right entry only. At a jump of size $z$, the exact update is
\begin{equation}
G_+=(\Id+zC)G_-(\Id+zC)^{\mathsf T}.
\end{equation}
This congruence preserves positive definiteness and determinant, even for arbitrarily large finite jumps. Between jumps the same determinant identity follows from the fundamental matrix representation; it is unnecessary to differentiate the determinant of a potentially poorly conditioned random matrix.

For prescribed initial auxiliary values $\rho_0>0$ and $\eta_0\in\R$, take $F(0)=\Id$ and choose
\begin{equation}
M=\begin{pmatrix}\rho_0^2&\rho_0\eta_0\\\rho_0\eta_0&\eta_0^2+\kappa/\rho_0^2\end{pmatrix}.
\end{equation}
The leading principal minor is positive and the determinant equals $\kappa$, so this matrix is positive definite. Consequently the construction covers every admissible initial auxiliary pair. Local uniqueness follows from local Lipschitz continuity of the auxiliary coefficients on the open set $\rho>0$, by localization of the stochastic equation. The constructed solution never reaches the boundary on a compact interval and its components are bounded there pathwise, since the fundamental matrix is càdlàg and the positive continuous denominator has a positive minimum. Local uniqueness therefore identifies the construction with the global positive auxiliary solution. This argument does not require a uniform deterministic lower bound on $\rho$.

\subsection{Random clock and reconstruction of physical trajectories}
The cancellation identity in \eqref{eq:cancel} has a further consequence. Define the continuous increasing random clock
\begin{equation}
\tau(t)=\int_0^t\rho(s)^{-2}\,ds.
\end{equation}
The integral is finite on every compact interval because the auxiliary function has a positive path-dependent minimum. In this clock the normalized state follows an ordinary rotation:
\begin{equation}
\begin{pmatrix}\sqrt\kappa Q(t)\\W(t)\end{pmatrix}
=e^{J\sqrt\kappa\tau(t)}\begin{pmatrix}\sqrt\kappa Q(0)\\W(0)\end{pmatrix}.
\end{equation}
The physical variables are recovered from $q=\rho Q$ and $p=(W+\eta q)/\rho$. Although $p$ and $\eta$ may jump, $Q$ and $W$ remain continuous. At a jump, $\Delta p=-cq\Delta L$ and $\Delta\eta=-c\rho\Delta L$, so the two terms in $\Delta W$ cancel. This identifies a mechanism distinct from the explicit angular jumps of the geometric model.

A useful quantitative interpretation is obtained by writing $G=HH^{\mathsf T}$ with $H=FM^{1/2}$. The invariant can then be expressed as
\begin{equation}
I=\frac{\kappa}{2}\|H^{-1}Y\|^2.
\end{equation}
The vector $H^{-1}Y$ is constant because both factors are propagated by the same fundamental matrix. The physical ellipse may stretch and rotate while its normalized coordinates remain unchanged in this moving frame. Since $\det G=\kappa$, the area of the ellipse $I\le r$ equals $2\pi r/\sqrt\kappa$, independent of time. The conservation law thus has a geometric interpretation even when the physical energy grows.

\subsection{Sensitivity to imperfect synchronization}
Exact cancellation requires matching stochastic coefficients. Suppose instead that the physical and auxiliary momentum equations use coefficients $c_q$ and $c_\rho$, respectively, driven by the same process. Set $b_*(t)=(c_\rho-c_q)\rho q$. The transformed equations become
\begin{equation}
dW=-\kappa Q\rho^{-2}dt+b_*dL,\qquad dQ=W\rho^{-2}dt.
\end{equation}
The invariant balance is now
\begin{equation}
dI=W_-b_*dL+\tfrac12 b_*^2d[L].
\end{equation}
For deterministic locally bounded Borel couplings, the coefficient is predictable because $q$ and $\rho$ are continuous adapted processes. For centered finite-variance forcing, localization gives a compensated local martingale with drift $\gamma b_*^2/2$. If the corresponding stochastic integrals are integrable on the full time interval, the expected invariant increase equals the expected integrated drift. Without such integrability the conclusion is only local. This calculation identifies the precise defect caused by unequal coupling and explains why synchronization is a structural condition rather than a generic property of multiplicative noise.

\section{Generalized conservation laws}
\subsection{Additive forcing}
For a deterministic positive auxiliary function solving \eqref{eq:pinney}, consider
\begin{equation}dq_n=p_n dt,\qquad dp_n=-\omega_n^2q_n dt+\sigma_n(t)dL_t.\end{equation}
With $B_n=\rho_n\sigma_n$ the transformed equations are
\begin{equation}dQ_n=P_n\rho_n^{-2}dt,\qquad dP_n=-\kappa_nQ_n\rho_n^{-2}dt+B_n dL_t.\end{equation}
Itô's formula gives the exact balance
\begin{equation}dI_n=P_{n-}B_n dL_t+\tfrac12B_n^2d[L]_t.\label{eq:balance}\end{equation}
For centered square-integrable Lévy processes define
\begin{equation}\gamma=a+\int z^2\nu(dz).\end{equation}
The predictable drift is
\begin{equation}\tfrac12\gamma B_n^2(t)dt.\end{equation}
\begin{theorem}[Compensated Ermakov martingale]\label{thm:mart}
Suppose the initial state is $\mathcal F_0$-measurable with integrable invariant, the deterministic auxiliary function is positive on compact intervals, and $B_n$ is deterministic and locally square-integrable. Then for centered square-integrable $L$,
\begin{equation}\mathfrak I_n(t)=I_n(t)-\tfrac\gamma2\int_0^t B_n^2(s)ds\end{equation}
is a true martingale with
\begin{equation}\E\mathfrak I_n(t)=\E I_n(0).\end{equation}
\end{theorem}
\begin{proof}In the normalized variables $(\sqrt{\kappa_n}Q_n,P_n)$, the deterministic drift is antisymmetric. Variation of constants and the stochastic integral isometry, together with $\mathcal F_0$-measurability of the initial state, give a bounded second moment on finite intervals. Hence the integral of $P_{n-}B_n$ against $L$ is square-integrable. The compensated quadratic variation integral is integrable because its increasing part has finite expectation $\gamma\int B_n^2$. Subtracting the drift in \eqref{eq:balance} proves the assertion without a fourth-moment assumption.\end{proof}
In particular,
\begin{equation}\E I_n(t)=\E I_n(0)+\tfrac\gamma2\int_0^t B_n^2(s)ds.\label{eq:mean}\end{equation}
For nonzero forcing and positive variance rate this expectation increases, excluding exact pathwise conservation of the original invariant.
\subsection{Geometric Hamiltonian conservation}
Define
\begin{equation}X_n=(\sqrt{\kappa_n}Q_n,P_n)^{\mathsf T},\quad J=\begin{pmatrix}0&1\\-1&0\end{pmatrix}.\end{equation}
With a deterministic positive auxiliary function, a locally integrable angular rate $a_n$ and constant real $g_n$, the compatible Marcus system is
\begin{equation}dX_n=a_n(t)JX_n dt+g_nJX_{n-}\diamond dL_t,\end{equation}
where
\begin{equation}a_n(t)=\sqrt{\kappa_n}/\rho_n^2(t).\end{equation}
Its exact solution is
\begin{equation}X_n(t)=\exp[J(\int_0^t a_n(s)ds+g_nL_t)]X_n(0).\end{equation}
\begin{theorem}[Exact geometric Ermakov conservation]\label{thm:geo}
Under the preceding assumptions, the quadratic invariant is preserved pathwise for every real Lévy driver in this model.
\end{theorem}
\begin{proof}Antisymmetry of $J$ gives
\begin{equation}(e^{J\theta})^{\mathsf T}e^{J\theta}=\Id.\end{equation}
Therefore
\begin{equation}I_n(t)=\tfrac12\|X_n(t)\|^2=\tfrac12\|X_n(0)\|^2.\end{equation}
\end{proof}
Figure~\ref{fig:geometry} illustrates the invariant circle. Unlike synchronized parametric forcing, geometric rotations generally introduce stochastic increments into both original canonical variables.
\fig{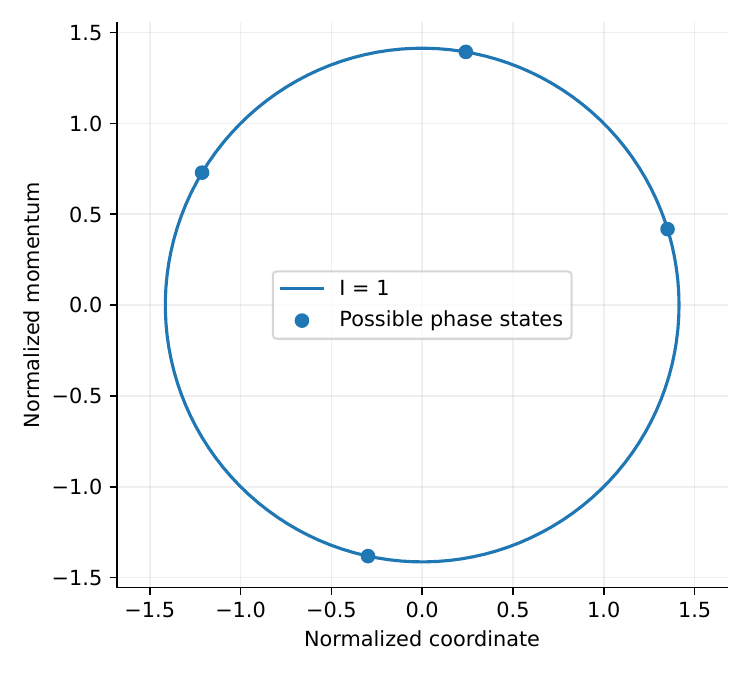}{Normalized invariant circle and possible stochastic phase states. Analytical illustration.}{fig:geometry}

\subsection{Conditional moments and the role of jump geometry}
For additive forcing, let $\theta(t)=\int_0^t a(s)ds$ and write $R(\theta)=e^{J\theta}$. Variation of constants gives the normalized solution
\begin{equation}
X(t)=R(\theta(t))X(0)+\int_0^t R(\theta(t)-\theta(s))e_2 B(s)dL_s.
\end{equation}
For centered square-integrable forcing and deterministic initial data the covariance matrix is
\begin{equation}
\operatorname{Cov}X(t)=\gamma\int_0^t B(s)^2 R(\theta(t)-\theta(s))e_2e_2^{\mathsf T}R(\theta(t)-\theta(s))^{\mathsf T}ds.
\end{equation}
Its trace equals $\gamma\int_0^t B^2ds$, recovering the mean invariant law. More generally, conditioning at time $s$ gives $\E[I(t)\mid\mathcal F_s]=I(s)+\frac\gamma2\int_s^t B^2du$. Thus compensation is a conditional statement, not merely an equality of unconditional means.

For rotational noise, the Marcus jump update $X_+=e^{g zJ}X_-$ preserves the norm. An Itô equation with the same written coefficient instead gives $X_+=(\Id+gzJ)X_-$ and hence
\begin{equation}
I_+=(1+g^2z^2)I_-.
\end{equation}
For the Brownian part the Itô equation likewise produces a positive radial drift, whereas the canonical correction $-ag^2X/2$ cancels that drift (here $a$ denotes the Brownian variance rate of the driver). This comparison demonstrates that specifying the stochastic integration convention is indispensable. In particular, replacing a Marcus jump by a first-order Euler increment can destroy an invariant even when the underlying deterministic rotation is computed exactly.

\section{Spectral invariants in scalar field theory}
Consider the spatially homogeneous stochastic modulation
\begin{equation}d\phi=\pi dt,\qquad d\pi=(\Delta\phi-m^2\phi)dt-c(t)\phi dL_t.\end{equation}
Its modal equations are
\begin{equation}dq_n=p_n dt,\qquad dp_n=-(\lambda_n+m^2)q_n dt-c(t)q_n dL_t.\end{equation}
For nonnegative deterministic weights $w_n$ define
\begin{equation}\mathcal I_N=\sum_{n=1}^N w_n I_n,\end{equation}
\begin{equation}\mathcal I=\sum_{n\ge1}w_nI_n.\end{equation}
\begin{theorem}[Collective spectral conservation]\label{thm:field}
Assume global modal solutions in one of the pathwise conserving regimes of Theorems~\ref{thm:param} and \ref{thm:geo}, nonnegative deterministic weights, existence of the reconstructed field in an appropriate space, and
\begin{equation}\sum_{n\ge1}w_nI_n(0)<\infty\quad\text{almost surely}.\end{equation}
Then
\begin{equation}\mathcal I(t)=\mathcal I(0)\quad\text{almost surely}.\end{equation}
\end{theorem}
\begin{proof}The countable intersection of the probability-one modal conservation events yields
\begin{equation}\mathcal I_N(t)=\mathcal I_N(0)\end{equation}
for all $N$ and all times. Initial summability permits passage to the limit.\end{proof}
The truncation error is exactly
\begin{equation}\mathcal I-\mathcal I_N=\sum_{n>N}w_nI_n(0).\end{equation}
Introduce diagonal spectral operators
\begin{equation}Re_n=\rho_ne_n,\quad Ee_n=\eta_ne_n,\quad Ke_n=\kappa_ne_n,\quad We_n=w_ne_n.\end{equation}
The field functional is (for geometric rotations the reconstructed field is not in general a solution of the synchronized momentum-shear field equation)
\begin{equation}\mathcal I=\tfrac12\|W^{1/2}(R\pi-E\phi)\|^2+\tfrac12\|W^{1/2}K^{1/2}R^{-1}\phi\|^2.\end{equation}
The expression is understood through the spectral series on its quadratic-form domain; individual operator products need not exist separately. Field well-posedness is a distinct issue \cite{daprato2014,peszat2007}. Energy equivalence additionally requires uniform coercivity of the weighted modal quadratic forms relative to $\operatorname{diag}(1+\lambda_n,1)$. Neither follows from initial summability alone. The homogeneous parametric case with a specific auxiliary normalization is treated by Theorem~\ref{thm:coercivity} below.

\subsection{Energy-space coercivity and a sufficient field existence argument}
For the synchronized field equation with an $\mathcal F_0$-measurable initial state in the energy space, a direct energy-space construction is available under bounded deterministic coefficients on compact time intervals. Let $\mathcal H=H_0^1(\Omega)\times L^2(\Omega)$ with norm squared $\sum_n[(1+\lambda_n)|q_n|^2+|p_n|^2]$. The free wave operator with reference mass squared one generates a strongly continuous unitary group $U(t)$ on this space. The remaining deterministic and stochastic terms are bounded linear operators
\begin{equation}
D(t)(\phi,\pi)=(0,(1-m^2(t))\phi),\qquad C(t)(\phi,\pi)=(0,-c(t)\phi).
\end{equation}
In the interaction representation $V(t)=U(-t)(\phi(t),\pi(t))$, the drift and noise operators are conjugated by the free evolution. Their norms remain bounded on compact intervals. For a square-integrable truncated Lévy driver, Picard iteration in the Hilbert space gives a unique adapted càdlàg solution with finite expected supremum of the squared norm for square-integrable initial data. Specifically, the drift integral is bounded by Cauchy--Schwarz and the martingale integral by the Hilbert-space maximal inequality, yielding an integral inequality for the expected supremum of the difference of successive iterates. Iteration of that inequality gives factorial decay on finite intervals. General finite initial states can be treated by localization.

For a general Lévy driver, retain the Brownian part and compensated small jumps and interlace the resulting square-integrable evolution with the finitely many large jumps on each compact interval. At each large jump the update is the bounded linear map $\Id+zC(t)$ in the original coordinates. The post-jump state is finite almost surely; localization permits restarting the construction even if its second moment is infinite. This yields a pathwise finite energy-space mild solution for the linear homogeneous model under the stated boundedness assumptions. The argument uses standard stochastic evolution methods \cite{peszat2007,daprato2014}; it does not give moment estimates for the untruncated heavy-tailed driver. Projecting the mild equation onto each eigenmode recovers the synchronized modal system. This provides one sufficient setting for the field existence assumption of Theorem~\ref{thm:field}.

The modal invariant has quadratic-form matrix
\begin{equation}
H_n=\begin{pmatrix}\eta_n^2+\kappa_n/\rho_n^2&-\rho_n\eta_n\\-\rho_n\eta_n&\rho_n^2\end{pmatrix},\qquad \det H_n=\kappa_n.
\end{equation}
If $D_n=\operatorname{diag}(1+\lambda_n,1)$ and constants $0<c_-\le c_+$ satisfy $c_-D_n\preceq w_nH_n\preceq c_+D_n$ uniformly in $n$, then summation gives
\begin{equation}
\frac{c_-}{2}\| (\phi,\pi)\|_{\mathcal H}^2\le\mathcal I\le\frac{c_+}{2}\| (\phi,\pi)\|_{\mathcal H}^2.
\end{equation}
The inequalities follow first for finite spectral sums and then by monotone convergence. In the constant positive mass case, $\kappa_n=1$, $\rho_n=\omega_n^{-1/2}$ and $w_n=\omega_n$ give exactly the deterministic field energy. For an arbitrary stochastic auxiliary family, the required uniform bounds are additional conditions and are not inferred from positivity of individual modes. For homogeneous forcing, however, a suitable normalization permits an explicit pathwise estimate.

\subsection{Uniform pathwise spectral coercivity for homogeneous forcing}\label{sec:coercivity}
We now remove the separate coercivity hypothesis in the spatially homogeneous parametric model, for a fixed reference-energy normalization. Write $d_n=1+\lambda_n$ and set
\begin{equation}
 \kappa_n=1,\qquad \rho_n(0)=d_n^{-1/4},\qquad
 \eta_n(0)=0,\qquad w_n=d_n^{1/2}.
 \label{eq:reference-normalization}
\end{equation}
In particular, $w_n H_n(0)=D_n=\operatorname{diag}(d_n,1)$.
Let
\begin{align}
 Z_t&=\int_0^t c(s)\,dL_s,\
 M_T&=\sup_{0\le s\le T}|Z_s|,\
 A_T&=\int_0^T\left(2|Z_s|+|1-m^2(s)-Z_s^2|\right)ds,\\
 C_T&=(1+M_T)^2e^{A_T}.
 \label{eq:energy_constant}
\end{align}
These quantities are finite almost surely for each finite $T$: $Z$ has càdlàg paths and the deterministic coefficients are locally bounded. The notation $m^2(t)$ denotes the given real mass-squared coefficient.

\begin{theorem}[Uniform pathwise energy equivalence]\label{thm:coercivity}
Assume the spatially homogeneous synchronized parametric system with deterministic continuous, locally bounded $c,m^2$, a real Lévy driver, and the auxiliary initialization \eqref{eq:reference-normalization}. There is an event of probability one on which, for every finite $T$, every $n$, and all $0\le t\le T$,
\begin{equation}
 C_T^{-1}D_n\preceq w_nH_n(t)\preceq C_T D_n .
 \label{eq:uniform-coercivity}
\end{equation}
For any $\mathcal F_0$-measurable initial state in $\mathcal H$ almost surely, the reconstructed field satisfies
\begin{equation}
 C_T^{-1}\|(\phi(t),\pi(t))\|_{\mathcal H}^2
 \le 2\mathcal I(t)\le
 C_T\|(\phi(t),\pi(t))\|_{\mathcal H}^2,
 \label{eq:energy-equivalence}
\end{equation}
and
\begin{equation}
 2\mathcal I(t)=\|(\phi(0),\pi(0))\|_{\mathcal H}^2 .
 \label{eq:exact-reference-energy}
\end{equation}
Moreover, letting $\Pi_N$ denote projection onto the first $N$ spatial modes in both components,
\begin{equation}
 \sup_{0\le t\le T}
 \|(\Id-\Pi_N)(\phi(t),\pi(t))\|_{\mathcal H}^2
 \le C_T\sum_{n>N}\big(d_n|q_n(0)|^2+|p_n(0)|^2\big).
 \label{eq:uniform-spectral-tail}
\end{equation}
The constants are path-dependent, independent of $n$, and no moment condition on $L$ is imposed.
\end{theorem}
\begin{proof}
For each mode define the transformed momentum $v_n=p_n+Zq_n$. Since $q_n$ is continuous of finite variation, its quadratic covariation with $Z$ is zero. The product rule, including all jumps, gives
\begin{equation}
 \begin{aligned}
 dq_n&=(v_n-Zq_n)\,dt,\\
 dv_n&=\big[-(\lambda_n+m^2+Z^2)q_n+Zv_n\big]dt .
 \end{aligned}
 \label{eq:pathwise-shear}
\end{equation}
Thus both $q_n$ and $v_n$ are locally absolutely continuous for each realization, even if $p_n$ jumps. On every compact interval the transformed coefficients are bounded for each fixed $n$. The common process $Z$ is identical for every mode.

Define $\mathcal E_n=(d_nq_n^2+v_n^2)/2$. Direct differentiation almost everywhere yields
\begin{equation}
 \frac{d\mathcal E_n}{dt}
 =-Zd_n q_n^2+Zv_n^2+(1-m^2-Z^2)q_nv_n .
 \label{eq:energy-derivative}
\end{equation}
Because $d_n\ge1$, $|q_nv_n|\le\mathcal E_n$. The first two terms have absolute value at most $2|Z|\mathcal E_n$. Hence
\begin{equation}
 \left|\frac{d\mathcal E_n}{dt}\right|
 \le (2|Z|+|1-m^2-Z^2|)\mathcal E_n.
\end{equation}
The two differential inequalities imply
$e^{-A_T}\mathcal E_n(0)\le\mathcal E_n(t)\le e^{A_T}\mathcal E_n(0)$ by Gronwall's inequality, including the zero solution.

For $Y=(q,p)^{\mathsf T}$ use $\|Y\|_{D_n}^2=Y^{\mathsf T}D_nY$. The shear $S_Z(q,p)=(q,p+Zq)$ and its inverse have operator norms at most $1+|Z|$ in this norm, since $d_n\ge1$. As $Z_0=0$, the fundamental propagator $F_n(0)=\Id$ therefore satisfies
\begin{equation}
 C_T^{-1}\|y\|_{D_n}^2
 \le \|F_n(t)y\|_{D_n}^2
 \le C_T\|y\|_{D_n}^2\qquad (y\in\mathbb R^2).
 \label{eq:propagator-energy}
\end{equation}
This estimate holds on a common full-probability event by the countability of the modes and the pathwise fundamental matrix construction. The same inequalities hold for $F_n(t)^{-1}$, by inserting $y=F_n(t)^{-1}x$ and rearranging.

By \eqref{eq:metric} and the normalization of the auxiliary matrix, $w_nH_n(t)=F_n(t)^{-\mathsf T}D_nF_n(t)^{-1}$. Applying the inverse-propagator inequalities to an arbitrary $x$ yields \eqref{eq:uniform-coercivity}. Summing nonnegative quadratic forms gives \eqref{eq:energy-equivalence}, while synchronized conservation and the initial normalization give \eqref{eq:exact-reference-energy}. Finally, summing the upper bound in \eqref{eq:propagator-energy} over $n>N$ proves \eqref{eq:uniform-spectral-tail}. For finite initial energy the right-hand side tends to zero. Thus finite modal reconstructions converge uniformly in time in $\mathcal H$ on compact intervals; the limit is adapted and càdlàg, and coincides with the energy-space mild solution constructed above by uniqueness and projection. This also establishes the quadratic-form domain of the normalized collective invariant as $\mathcal H$ at each time.
\end{proof}

This result is not conservation of the instantaneous physical Hamiltonian and does not supply deterministic bounds uniform over realizations, or any moment bounds for $C_T$. The argument depends on the common momentum shear, not merely on positivity of the auxiliary metric. It does not apply directly to general spatially varying noise, nonlinear coupling between modes, or the distinct geometric rotation model. In particular, the increasing high-frequency weights in \eqref{eq:reference-normalization} are a deliberate choice rather than arbitrary spectral weights. Supplementary code checks the derivative identity symbolically and tests the matrix and tail estimates for 256 Dirichlet modes along three prescribed finite-jump paths. These are deterministic stress checks of the formulas, separate from the stochastic experiments; they do not establish the theorem or quantify its probability of occurrence.

\subsection{Collective compensation under additive field forcing}
Consider additive modal forcing under the hypotheses of Theorem~\ref{thm:mart} with nonnegative deterministic weights, deterministic transformed coefficients $B_n$, and centered square-integrable Lévy drivers of common variance rate $\gamma$ relative to a common filtration. Independence between modes is not required for the following argument. Assume $\E\sum_n w_nI_n(0)<\infty$ and $\int_0^T\sum_n w_nB_n^2(s)ds<\infty$. The finite-dimensional compensated sum is a martingale by linearity. The mean identity and monotone convergence give
\begin{equation}
\E\mathcal I(t)=\E\mathcal I(0)+\frac\gamma2\int_0^t\sum_n w_nB_n^2(s)ds.
\end{equation}
The tail of the uncompensated sum converges to zero in $L^1$ at each fixed time, as does the deterministic compensation tail. Conditional expectation is continuous in $L^1$, so passage to the limit in the finite-sum martingale identity establishes a collective compensated martingale. This argument establishes the observable independently of any assertion of spatial regularity beyond the summability assumptions. In particular, it remains valid for a common driver that induces cross-modal correlations.

\section{Fractional dynamics and stochastic phase mixing}
\subsection{Fractional observables}
For additive symmetric stable forcing with $0<\alpha<2$, $D_\alpha>0$ and deterministic $B_n$ locally in $L^\alpha$, the generator in $(Q,P)$ coordinates is
\begin{equation}\mathcal A_{\alpha,n}(t)=\frac{P}{\rho_n^2}\partial_Q-\frac{\kappa_nQ}{\rho_n^2}\partial_P-D_\alpha|B_n|^\alpha(-\partial_P^2)^{\alpha/2}.\end{equation}
The fractional Laplacian has Fourier multiplier
\begin{equation}\mathcal F[(-\partial_P^2)^{\alpha/2}f](k)=|k|^\alpha\widehat f(k).\end{equation}
For deterministic initial data and a nontrivial stable convolution,
\begin{equation}\E I_n(t)=\infty,\end{equation}
whereas
\begin{equation}\E I_n^\beta(t)<\infty,\qquad 0<\beta<\alpha/2.\end{equation}
Indeed the normalized state is a deterministic rotation plus a stable vector with at least one nondegenerate projection. Stable moments of order $r$ exist precisely below $\alpha$ \cite{samorodnitsky1994}. Since $I_n$ is half the squared norm, the stated threshold follows. Define
\begin{equation}V_{\beta,\delta}(I)=(I+\delta)^\beta-\delta^\beta,\quad \delta>0.\end{equation}
With $Z_n=(Q_n,P_n)^{\mathsf T}$ the compensated observable is
\begin{equation}V_{\beta,\delta}(I_n(t))-\int_0^t\mathcal A_{\alpha,n}(s)(V_{\beta,\delta}\circ I_n)(Z_n(s-))ds.\end{equation}
It is a local martingale under the generator-domain and local integrability assumptions. Large jumps are integrable because $2\beta<\alpha$; local smoothness controls the compensated small-jump remainder. The nonlocality here is in state space, not necessarily in physical space \cite{kwasnicki2017}.
\subsection{Angular diffusion}
For positive initial invariant and deterministic auxiliary trajectories write
\begin{equation}X_n=\sqrt{2I_n}(\cos\vartheta_n,-\sin\vartheta_n)^{\mathsf T}.\end{equation}
Then
\begin{equation}dI_n=0,\qquad d\vartheta_n=a_n(t)dt+g_n dL_t.\end{equation}
For symmetric stable forcing with constant $g_n$, the circle law satisfies the following equation in the weak sense (and has a smooth density at positive times if $g_n\ne0$):
\begin{equation}\partial_t f_n=-a_n\partial_\vartheta f_n-D_\alpha|g_n|^\alpha(-\partial_\vartheta^2)^{\alpha/2}f_n.\end{equation}
With Fourier convention $\widehat f_k=\int e^{-ik\vartheta}f(\vartheta)d\vartheta$,
\begin{equation}\widehat f_{n,k}(t)=\widehat f_{n,k}(0)e^{-ik\int_0^t a_n ds}e^{-D_\alpha|kg_n|^\alpha t}.\end{equation}
For deterministic initial phases the coherence is
\begin{equation}C_{n,k}(t)=e^{-D_\alpha|kg_n|^\alpha t}.\label{eq:coherence}\end{equation}
Figure~\ref{fig:phase} illustrates this decay; the terminal markers are Monte Carlo estimates discussed in Section~\ref{sec:numerics}.
\fig{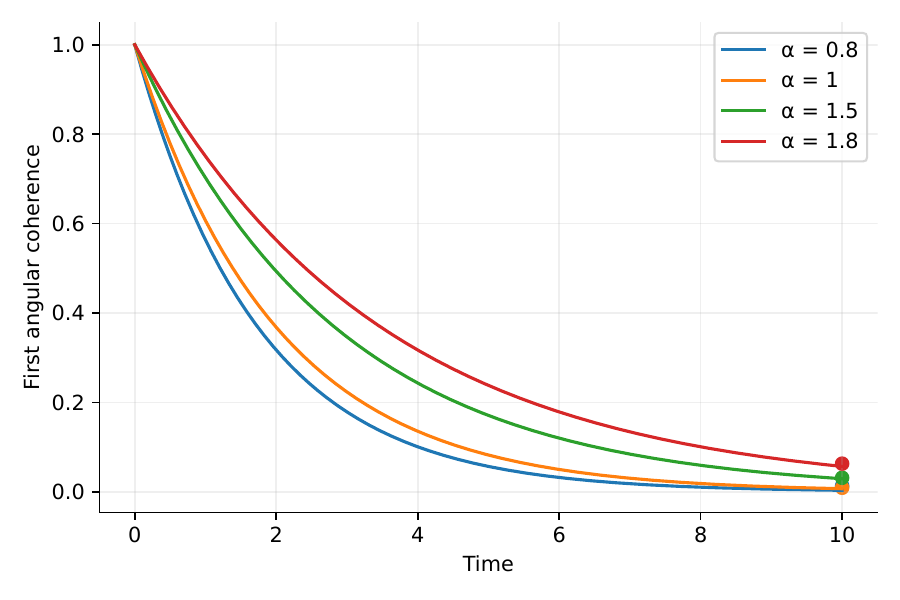}{Analytical first angular coherence for four stable indices, with terminal Monte Carlo estimates.}{fig:phase}
\subsection{Angular entropy}
Define
\begin{equation}\mathcal S_n=-\int_0^{2\pi} f_n\ln f_n\,d\vartheta.\end{equation}
\begin{theorem}[Conservation and angular entropy production]\label{thm:entropy}
For deterministic auxiliary functions and a sufficiently regular positive angular density in the symmetric stable geometric model, $0<\alpha<2$, $D_\alpha>0$, $g_n\ne0$ and positive initial invariant,
\begin{equation}I_n(t)=I_n(0),\qquad d\mathcal S_n/dt\ge0.\end{equation}
\end{theorem}
\begin{proof}Periodic transport contributes zero. Fractional diffusion gives
\begin{equation}d\mathcal S_n/dt=D_\alpha|g_n|^\alpha\mathcal D_\alpha(f_n,\ln f_n),\end{equation}
where the periodic fractional Dirichlet form is
\begin{equation}\mathcal D_\alpha(f,\ln f)=\tfrac12\iint [f(\theta)-f(\varphi)][\ln f(\theta)-\ln f(\varphi)]K_\alpha(\theta-\varphi)d\theta d\varphi.\end{equation}
The kernel is nonnegative \cite{roncal2016}; monotonicity of the logarithm gives the inequality. Invariant conservation follows from Theorem~\ref{thm:geo}.\end{proof}
Exponential Fourier damping implies uniform convergence of the density for large times and hence
\begin{equation}f_n\to(2\pi)^{-1},\qquad \mathcal S_n\to\ln(2\pi).\end{equation}
This is angular Shannon entropy, not thermodynamic entropy.
\subsection{Intermodal coherence and resonances}
For common stable forcing and deterministic initial phases,
\begin{equation}\vartheta_n-\vartheta_m=\overline\vartheta_n-\overline\vartheta_m+(g_n-g_m)L_t,\end{equation}
where the barred phases include deterministic drift. Thus
\begin{equation}|\mathcal C_{nm}|=e^{-D_\alpha|g_n-g_m|^\alpha t}.\end{equation}
For $N$ modes,
\begin{equation}|\E e^{i\boldsymbol k\cdot\boldsymbol\vartheta(t)}|=e^{-D_\alpha|\boldsymbol k\cdot\boldsymbol g|^\alpha t}.\end{equation}
Define
\begin{equation}\mathcal R_{\boldsymbol g}=\{\boldsymbol k\in\mathbb Z^N:\boldsymbol k\cdot\boldsymbol g=0\}.\end{equation}
\begin{theorem}[Selective stochastic mixing]\label{thm:resonance}
For common symmetric stable forcing with $0<\alpha<2$, $D_\alpha>0$, deterministic auxiliary functions and deterministic initial phases, the protected Fourier amplitudes are precisely those in the resonance lattice. If
\begin{equation}\mathcal R_{\boldsymbol g}=\{\boldsymbol0\},\end{equation}
the angular law converges weakly to Haar probability measure on the torus.
\end{theorem}
\begin{proof}Every nonresonant Fourier amplitude decays to zero. Resonant amplitudes remain unchanged, although their deterministic phases may evolve. Density of trigonometric polynomials in continuous functions on the torus proves weak convergence in the nonresonant case.\end{proof}
No uniform spectral gap is implied. Figure~\ref{fig:relative} illustrates the protected relative phase for equal couplings.
\fig{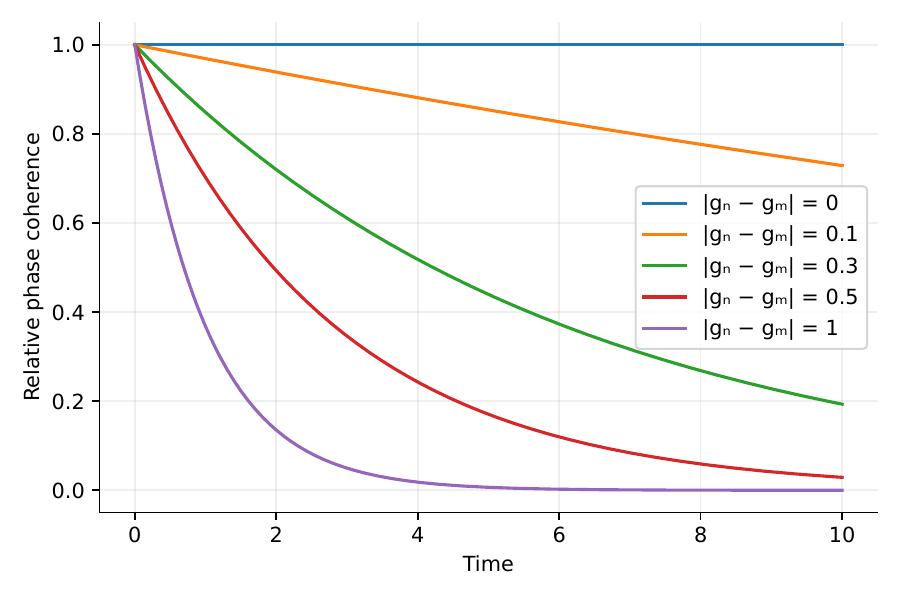}{Analytical relative phase coherence for common stable forcing with $\alpha=1.5$ and different coupling differences.}{fig:relative}

\subsection{Stable convolution and fractional moment estimates}
For deterministic initial data, the characteristic function of the stochastic convolution in normalized coordinates follows by approximating its deterministic integrand with step functions and using independent Lévy increments. With $k\in\R^2$ it is
\begin{equation}
\exp\left[-D_\alpha\int_0^t|B(s)k^{\mathsf T}R(\theta(t)-\theta(s))e_2|^\alpha ds\right].
\end{equation}
Each coordinate is therefore a symmetric stable random variable with scale determined by the corresponding projection of the rotated forcing. For $0<r<\alpha$, the stable moment formula and the elementary inequality bounding the norm by the sum of coordinate magnitudes give
\begin{equation}
\E\|X(t)-R(\theta(t))X(0)\|^r\le C_{\alpha,r}\left(D_\alpha\int_0^t|B(s)|^\alpha ds\right)^{r/\alpha}.
\end{equation}
If the forcing is nontrivial on a set of positive measure, at least one coordinate has positive stable scale. That coordinate has infinite absolute moment of order $r\ge\alpha$ for $0<\alpha<2$, and adding a deterministic shift cannot restore finiteness. Taking $r=2\beta$ gives the exact fractional invariant threshold. This reasoning also shows why finite empirical means of the quadratic invariant are not evidence for a finite population mean.

For the regularized observable $V_{\beta,\delta}$, the compensated jump generator can be written using the symmetric Lévy measure $\nu_\alpha$ of the driver as
\begin{align}
\mathcal A(V\circ I)(Q,P)=\int_{\R\setminus\{0\}}\big[&V(I(Q,P+Bz))-V(I(Q,P))\\
&-\mathbf1_{|z|<1}Bz\partial_P(V\circ I)(Q,P)\big]\nu_\alpha(dz).
\end{align}
The deterministic oscillator contribution vanishes because it is tangent to the invariant ellipses. For each fixed $B$, on compact state sets the small-jump remainder is bounded by a constant times $z^2$, while the large-jump contribution grows at most as $1+|z|^{2\beta}$. For a time-dependent coefficient in $L^\alpha$, changing variables to the jump increment $y=B(s)z$ scales the symmetric stable jump measure by $|B(s)|^\alpha$. The difference between the two small-jump truncation conventions integrates to zero by symmetry (over a finite annulus when $B(s)\ne0$). Consequently the locally bounded generator and the compensated small-jump and large-jump terms have time-integrable bounds proportional to $|B(s)|^\alpha$, since $2\beta<\alpha$. Localization before leaving compact state sets justifies the local martingale formulation. A global martingale statement requires additional integrability and is not inferred solely from the pointwise generator formula.

\subsection{Quantitative angular mixing and resonant subspaces}
For a single angular mode with $g\ne0$, define $d=D_\alpha|g|^\alpha$. For any initial probability law the Fourier coefficients have modulus at most one. At positive time the Fourier series of the evolved density is absolutely convergent because $\sum_{k\ge1}e^{-d k^\alpha t}<\infty$. In particular,
\begin{equation}
\left\|f(t)-\frac1{2\pi}\right\|_\infty\le\frac1\pi\sum_{k\ge1}e^{-d k^\alpha t}.
\end{equation}
For $t\ge t_0>0$ the right side is bounded by a finite constant depending on $t_0$ times $e^{-dt}$. Thus the single-mode mixing rate has a spectral interpretation. Once the density is uniformly close to equilibrium, the relative entropy is bounded by a constant times the squared uniform deviation, by Taylor expansion of $x\log x$ around the uniform density. This yields an asymptotic entropy deficit of order $e^{-2dt}$ or faster. It does not assert that the same bound holds at the initial time for singular initial laws.

For common forcing on the $N$-torus, let $\boldsymbol b(t)=\int_0^t\boldsymbol a(s)ds$ and consider the law in the moving frame $\boldsymbol\vartheta(t)-\boldsymbol b(t)$. The closure $H_{\boldsymbol g}$ of the one-parameter subgroup $\{s\boldsymbol g\bmod 2\pi:s\in\R\}$ is a compact subgroup. Its annihilator consists precisely of the integer vectors in $\mathcal R_{\boldsymbol g}$. Haar probability on this subgroup has Fourier coefficients equal to one on the annihilator and zero elsewhere: translation invariance forces a coefficient to vanish whenever the corresponding character is nonconstant on the subgroup. The limiting Fourier coefficients of the moving-frame law agree with those of Haar probability translated by the initial phase. Density of trigonometric polynomials therefore proves weak convergence to that translated measure, including the resonant case. In the laboratory frame, deterministic phase drift may prevent convergence to a fixed measure.

For example, equal couplings in two modes produce a diagonal subgroup, leaving the phase difference deterministic. A rational ratio of two nonzero couplings produces a nontrivial integer resonance, whereas an irrational ratio eliminates exact resonances. Even in the latter case there may exist integer vectors of arbitrarily large norm for which $|\boldsymbol k\cdot\boldsymbol g|$ is arbitrarily small. Indeed, the pigeonhole principle applied to fractional parts of integer multiples of an irrational ratio yields arbitrarily accurate rational approximations. Hence the single-mode exponential mixing estimate cannot be transferred uniformly to all torus Fourier modes. This distinction is relevant when interpreting coherence of observables involving many spectral components.

\section{Numerical methods and computational results}\label{sec:numerics}
Let $R(\theta)=e^{J\theta}$ and $e_2=(0,1)^{\mathsf T}$. The additive splitting scheme uses a deterministic rotation followed by a momentum kick:
\begin{equation}X_{n,j+1}=R(\Delta\theta_{n,j})X_{n,j}+B_n(t_j)e_2\Delta L_j.\end{equation}
For centered finite-variance increments, conditional expectation gives the discrete martingale
\begin{equation}\mathfrak I_{n,j}=I_{n,j}-\tfrac{\gamma h}{2}\sum_{\ell<j}B_n^2(t_\ell).\end{equation}
The geometric update is
\begin{equation}X_{n,j+1}=R(\Delta\theta_{n,j}+g_n\Delta L_j)X_{n,j},\end{equation}
and in exact arithmetic
\begin{equation}I_{n,j+1}=I_{n,j}.\end{equation}
The parametric momentum shear is
\begin{equation}S_n(z)=\begin{pmatrix}1&0\\-c_n(t_j)z&1\end{pmatrix}.\end{equation}
The fundamental matrix update is
\begin{equation}F_{n,j+1}=S_n(\Delta L_j)D_{n,j}F_{n,j},\end{equation}
where $D_{n,j}$ is the exact frozen midpoint-frequency propagator. Both factors have determinant one, so
\begin{equation}\det F_{n,j+1}=\det F_{n,j}.\end{equation}
Reconstruct the auxiliary matrix through
\begin{equation}G_{n,j}=F_{n,j}M_nF_{n,j}^{\mathsf T}.\end{equation}
\begin{proposition}[Strong terminal convergence]\label{prop:strong}
For centered square-integrable $L$, deterministic bounded continuously differentiable $a_n,B_n$, a common initial state and common Lévy increments on a uniform grid $T=Mh$, and exact angular increments, the additive scheme satisfies
\begin{equation}(\E\|X_n(T)-X_{n,M}\|^2)^{1/2}\le Ch.\end{equation}
\end{proposition}
\begin{proof}The exact terminal stochastic convolution has integrand $R(\int_s^T a_n)B_n(s)e_2$. On each interval the numerical integrand is $R(\int_{t_{j+1}}^T a_n)B_n(t_j)e_2$. Bounded derivatives imply a uniform difference of order $h$. The stochastic integral isometry bounds the squared terminal error by $\gamma TC^2h^2$.\end{proof}
For strictly positive initial invariants, define the maximum relative error over paths and time steps as
\begin{equation}\varepsilon_I^{\max}=\max_{r,j}|I_{n,j}^{(r)}-I_{n,0}^{(r)}|/I_{n,0}^{(r)}.\end{equation}
For the spectral benchmark choose
\begin{equation}I_n(0)=n^{-4},\quad w_n=1.\end{equation}
Then
\begin{equation}\mathcal I(0)=\zeta(4)=\pi^4/90.\end{equation}
Writing $\mathcal E_N=\mathcal I(0)-\mathcal I_N(0)=\sum_{n>N}n^{-4}$, the integral test gives
\begin{equation}\frac1{3(N+1)^3}\le\mathcal E_N\le\frac1{3N^3},\end{equation}
so
\begin{equation}\mathcal E_N\sim\frac1{3N^3}.\end{equation}
\subsection{Experimental configuration}
The modal experiment uses $\omega^2(t)=2+0.25\cos(0.8t)$, $\kappa=1$, and deterministic auxiliary initial conditions $\rho(0)=2.25^{-1/4}$, $\dot\rho(0)=0$. The auxiliary equation and angular integral are evaluated with adaptive integration (relative tolerance $10^{-11}$, absolute tolerance $10^{-13}$). The additive and geometric models start at $X(0)=(\sqrt2,0)^{\mathsf T}$. The parametric model instead starts with $F(0)=M=\Id$, $Y(0)=(\sqrt2,0)^{\mathsf T}$ and $c=0.1$. These different auxiliary initializations yield the same initial invariant, not identical physical trajectories. Table~\ref{tab:params} summarizes the experiment. Stable increments are generated by the method of Chambers, Mallows and Stuck~\cite{chambers1976}.
\begin{table}[htbp]\centering\caption{Simulation parameters.}\label{tab:params}\begin{tabular}{ll}\toprule Parameter&Value\\\midrule Terminal time, step&10, 0.01\\Paths per regime&10,000\\Random seed&2026\\Gaussian variance rate&0.25\\Poisson rate, jump variance&2, 0.125\\Stable indices&0.8, 1.0, 1.5, 1.8\\Stable intensity, geometric coupling&1, 0.5\\Transformed additive coefficient&1\\\bottomrule\end{tabular}\end{table}
\subsection{Compensated and fractional statistics}
Equation~\eqref{eq:mean} predicts a terminal mean of 2.25 in both finite-variance regimes. Table~\ref{tab:mean} and Figure~\ref{fig:mean} show agreement within approximately 1.4 standard errors. These discrepancies are consistent with sampling variability and do not establish either a bias or its absence. For stable forcing the population quadratic mean is infinite; Table~\ref{tab:stable} reports medians and fractional moments with $\beta=0.15$ instead.
\begin{table}[htbp]\centering\caption{Terminal finite-variance Monte Carlo statistics.}\label{tab:mean}\begin{tabular}{lrrr}\toprule Driver&Mean&Standard error&Compensated mean\\\midrule Gaussian&2.221939&0.020079&0.971939\\Poisson&2.220935&0.020657&0.970935\\\bottomrule\end{tabular}\end{table}
\fig{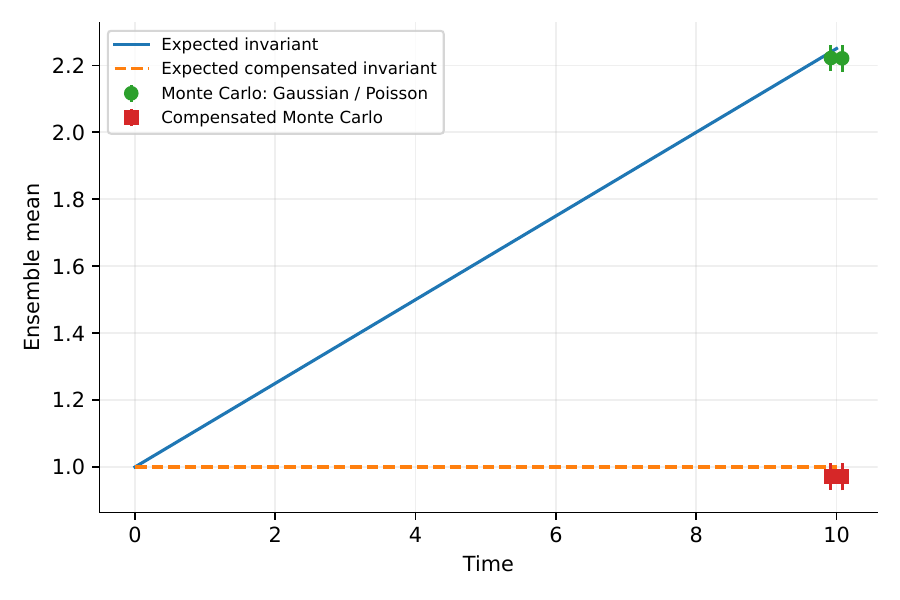}{Expected invariant and compensated expectation, with terminal Monte Carlo estimates and approximate 95\% confidence intervals. The markers are displaced slightly in time for visibility; all estimates refer to $T=10$.}{fig:mean}
\begin{table}[htbp]\centering\caption{Terminal stable statistics.}\label{tab:stable}\begin{tabular}{rrr}\toprule $\alpha$&Median $I$&Mean $I^{0.15}$\\\midrule .8&215.390750&2.760142\\1&65.186789&2.121703\\1.5&14.490296&1.544676\\1.8&9.431630&1.399006\\\bottomrule\end{tabular}\end{table}
\subsection{Pathwise conservation and conditioning}
Table~\ref{tab:errors} and Figure~\ref{fig:errors} compare maximum errors. The geometric method remains near floating-point precision. The parametric reconstruction exhibits larger errors under extreme stable fluctuations, plausibly due to cancellation in $\rho p-\eta q$. This is a conditioning observation, not a proof of its cause or of general convergence.
\begin{table}[htbp]\centering\caption{Maximum relative invariant errors.}\label{tab:errors}\begin{tabular}{lrr}\toprule Driver&Marcus&Parametric\\\midrule Gaussian&$1.84\times10^{-14}$&$2.58\times10^{-14}$\\Poisson&$1.47\times10^{-14}$&$2.26\times10^{-14}$\\0.8&$1.80\times10^{-14}$&$2.67\times10^{-3}$\\1.0&$1.80\times10^{-14}$&$2.14\times10^{-6}$\\1.5&$1.71\times10^{-14}$&$1.59\times10^{-12}$\\1.8&$1.87\times10^{-14}$&$1.13\times10^{-13}$\\\bottomrule\end{tabular}\end{table}
\fig{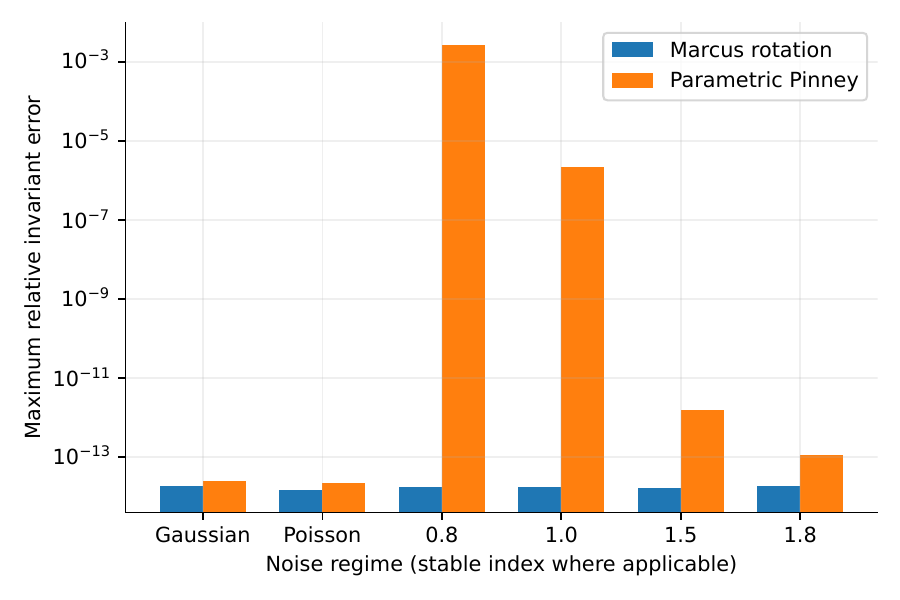}{Maximum relative invariant errors over all simulated paths and time steps.}{fig:errors}
\subsection{Angular coherence and convergence}
\begin{figure}[htbp]\centering\begin{subfigure}{.49\linewidth}\includegraphics[width=\linewidth]{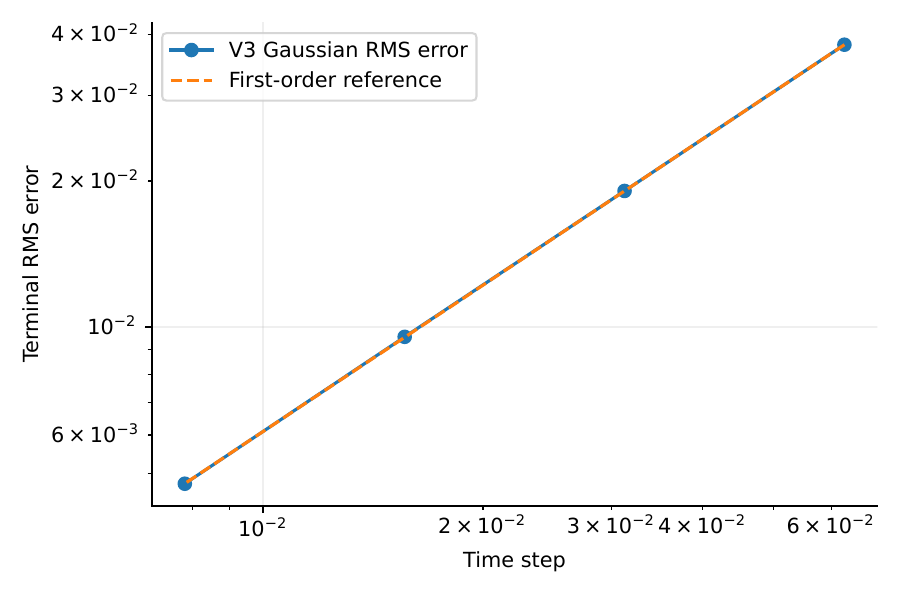}\caption{Temporal refinement}\end{subfigure}\begin{subfigure}{.49\linewidth}\includegraphics[width=\linewidth]{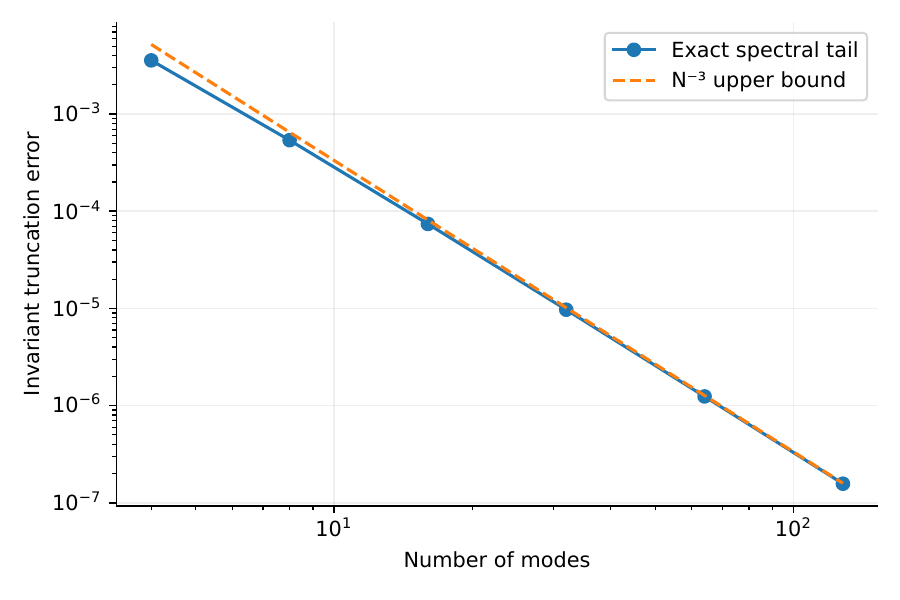}\caption{Spectral tail}\end{subfigure}\caption{Numerical Gaussian temporal convergence and analytical spectral truncation.}\label{fig:conv}\end{figure}

Table~\ref{tab:phase} compares the terminal coherence with \eqref{eq:coherence}. The modulus of the empirical complex mean has positive finite-sample bias near zero; the complex mean itself has root-mean-square sampling error at most $1/\sqrt{10000}=0.01$.
\begin{table}[htbp]\centering\caption{Terminal first angular coherence.}\label{tab:phase}\begin{tabular}{rrr}\toprule $\alpha$&Theory&Monte Carlo\\\midrule .8&0.003204&0.013116\\1&0.006738&0.008950\\1.5&0.029143&0.031268\\1.8&0.056600&0.062864\\\bottomrule\end{tabular}\end{table}
The temporal refinement experiment uses a constant angular frequency 1.5, terminal time 2, Gaussian standard deviation rate coefficient 0.5, 10,000 paths and seed 2027. A coupled Gaussian convolution reference uses fine intervals of length $1/1024$ and quadrature of the covariance. Table~\ref{tab:conv} reports terminal RMS errors. The observed first-order behavior is consistent with Proposition~\ref{prop:strong}. For this constant-rate benchmark with $a=1.5$, $B=1$, $\gamma=0.25$ and $T=2$, the exact mean-square error is $2\gamma T[1-\sin(ah)/(ah)]$, obtained by integrating the squared difference of the two rotating integrands on each step. The four recorded RMS values differ from this theoretical RMS by less than $0.4\%$. Figure~\ref{fig:conv} contrasts temporal convergence and the analytical spectral tail; the latter is not a simulation of the reconstructed spatial field.
\begin{table}[htbp]\centering\caption{Gaussian strong terminal convergence.}\label{tab:conv}\begin{tabular}{rrr}\toprule Step&RMS error&Order\\\midrule 1/16&0.03815266&--\\1/32&0.01908027&0.99970\\1/64&0.00955820&0.99727\\1/128&0.00476554&1.00410\\\bottomrule\end{tabular}\end{table}

\subsection{Error constants and numerical conditioning}
The terminal strong-error estimate can be made explicit for the additive splitting. Let $A_*=\sup_{[0,T]}|a_n|$, $B_*=\sup|B_n|$ and $B'_*=\sup|B_n'|$. Orthogonality and the bound $\|R(x)-R(y)\|\le|x-y|$ imply that the exact and numerical terminal integrands differ on each interval by at most $(A_*B_*+B'_*)h$. The stochastic integral isometry consequently gives
\begin{equation}
\E\|X(T)-X_M\|^2\le\gamma T(A_*B_*+B'_*)^2h^2.
\end{equation}
This estimate assumes exact deterministic angular increments and identical Lévy increments in the reference and approximate solutions. An independently simulated reference would include sampling noise unrelated to discretization. For stable drivers, a corresponding deterministic integrand estimate controls the stable scale of the terminal error, yielding an $r$th absolute moment bound of order $h^r$ for $0<r<\alpha$ by the preceding stable convolution argument. This is a fractional-moment statement, not a mean-square convergence claim.

For the parametric method, preservation of the discrete invariant follows from using the same determinant-one update for the physical state and fundamental matrix. If $Y_{j+1}=K_jY_j$ and $G_{j+1}=K_jG_jK_j^{\mathsf T}$, then $Y_{j+1}^{\mathsf T}G_{j+1}^{-1}Y_{j+1}=Y_j^{\mathsf T}G_j^{-1}Y_j$. This algebraic identity is independent of the time-step error of $K_j$. Consequently invariant preservation alone cannot establish trajectory convergence. An inaccurate approximation can preserve the same quadratic form exactly if it propagates both factors consistently.

The numerical reconstruction of $W=\rho p-\eta q$ involves subtraction. In standard floating-point arithmetic the absolute rounding error of this operation, including the two products, is bounded to first order by a constant times the unit roundoff multiplied by $|\rho p|+|\eta q|$, assuming no overflow or underflow. The relative error can therefore be large when the exact difference is small. Likewise the condition number of $G=HH^{\mathsf T}$ in the Euclidean norm is the square of that of $H$. Solving a linear system with $H$ rather than explicitly forming $G^{-1}$ avoids squaring the matrix condition number, although it does not eliminate ill-conditioning. These observations explain plausible numerical mechanisms behind the reported errors; a separate condition-number experiment would be needed to quantify their contribution for the simulated paths.

The Monte Carlo summaries also require distinct interpretations. The finite-variance Gaussian and compound Poisson examples used here have finite fourth moments, so the terminal sample mean of the quadratic invariant admits an ordinary standard-error estimate. For stable forcing the chosen fractional exponent $\beta=0.15$ satisfies $4\beta<\alpha$ for all simulated indices, ensuring finite variance of $I^\beta$ under the deterministic initial conditions. This makes fractional-moment sampling more suitable than quadratic averaging. The maximum pathwise error is an extreme statistic and depends on the number of paths and time steps; it is not an estimate of a universal error bound.

\section{Discussion and physical implications}
The synchronized parametric formulation preserves the original kinematic relation between field amplitude and canonical momentum. A spatially homogeneous stochastic modulation of the effective squared mass provides one mathematical interpretation. The geometric Marcus formulation instead acts through rotations of normalized coordinates. These models are distinct and should not be interpreted as interchangeable physical perturbations.

The coexistence of exact invariant conservation and increasing angular entropy demonstrates that a preserved quadratic observable does not imply preservation of statistical organization. Common forcing can selectively preserve correlations, as characterized by the resonance lattice. Angular entropy is not thermodynamic entropy, and the invariant is not necessarily the physical energy.

The analysis is limited to linear spectrally decoupled systems. Nonlinear interactions and uniform coercivity for arbitrary auxiliary initializations or spatially varying noise require additional investigation; the energy-space construction and Theorem~\ref{thm:coercivity} establish mild well-posedness and normalized pathwise coercivity for the stated bounded homogeneous coefficients, not for general spatial noise. Numerical preservation in exact arithmetic does not guarantee uniform floating-point accuracy, especially for heavy-tailed parametric forcing. The original simulations concern modal dynamics; the separate analytical estimate \eqref{eq:uniform-spectral-tail} supplies uniform energy-space truncation convergence for the normalized homogeneous shear model. Potential cosmological, relativistic and quantum extensions remain prospective.

\subsection{Scope of extensions and physical interpretation}
The synchronized scalar field model can be interpreted as a stochastic modulation of a spatially homogeneous effective mass. This interpretation is mathematical: a Lévy increment acts in the momentum equation and need not correspond to a differentiable mass history. The auxiliary field is defined mode by mode, and its nonlinear inverse-cubic term is not in general the spectral projection of a local nonlinear scalar field equation. Thus the collective invariant should be viewed as a spectral quadratic functional rather than a local Noether current.

If a deterministic nonlinear potential is added, the modal momentum equation acquires the projected nonlinear force $-\mathcal U_n(\phi,t)dt$. Keeping the same synchronized auxiliary equation gives
\begin{equation}
dI_n=-\rho_n W_n\mathcal U_n(\phi,t)dt.
\end{equation}
The common stochastic term still cancels, but nonlinear coupling generates a finite-variation contribution along the random trajectory. For finite truncations the weighted sum of these terms determines the collective invariant defect. An infinite-dimensional version requires convergence of the interaction series. Special potentials might admit additional compensating structures, but no such general nonlinear conservation theorem is claimed here.

The distinction between the synchronized and rotational models is equally important in prospective quantum or relativistic applications. A random canonical rotation may motivate a unitary representation in an oscillator Hilbert space, but the construction of a self-adjoint field Hamiltonian, the definition of the stochastic propagator and the treatment of infinitely many modes require separate analysis. Likewise, time-dependent frequencies in cosmological perturbation theory can motivate the auxiliary construction (see the distinct deterministic scalar-field cosmology setting in \cite{hawkins2002}), without implying that the present noise model is derived from a specific spacetime geometry. These limitations delineate the scope of the results and prevent the mathematical conservation identities from being interpreted as established physical predictions.

\section{Supplementary analytical identities}\label{sec:extended}
The following identities complement the main results. For notational simplicity, the mode index $n$ is omitted in the following identities.
\subsection{Deterministic and Hamiltonian identities}
For smooth free fields, integration by parts in the energy balance gives $\dot H=\tfrac12(d(m^2)/dt)\|\phi\|^2$. For independent deterministic solutions $u,v$, writing $z=(u,v)^{\mathsf T}$ and $\rho^2=z^{\mathsf T}Mz$, differentiation gives
\begin{equation}
\rho^3(\ddot\rho+\omega^2\rho)=(z^{\mathsf T}Mz)(\dot z^{\mathsf T}M\dot z)-(z^{\mathsf T}M\dot z)^2=\det M\,\mathcal W^2.
\end{equation}
On the extended canonical space, $H_0=(p^2+\omega^2q^2+\eta^2+\omega^2\rho^2+\kappa/\rho^2)/2$ and $I=(W^2+\kappa q^2/\rho^2)/2$, with $W=\rho p-\eta q$. The derivatives of $I$ in the order $(q,p,\rho,\eta)$ are $(-\eta W+\kappa q/\rho^2,\rho W,pW-\kappa q^2/\rho^3,-qW)$. Substitution yields $\{I,H_0\}=\kappa q(\rho p-\eta q-W)/\rho^3=0$. Noise Hamiltonians that are functions of $I$ also commute with it.
\subsection{Itô criteria and collective estimates}
For an Itô state with drift $b$, diffusion $\Sigma$ and jump increment $K(x,z)$, using compensation of small jumps and uncompensated large jumps, the generator is
\begin{equation}
\mathcal A f=b\cdot\nabla f+\tfrac12\operatorname{tr}(\Sigma\Sigma^{\mathsf T}D^2f)+\int[f(x+K)-f(x)-\mathbf1_{|z|<1}\nabla f\cdot K]\nu(dz).
\end{equation}
Under the usual local integrability and semimartingale characteristic assumptions, exact conservation requires zero generator almost everywhere in time, zero continuous martingale coefficient (in the diffusion covariance directions), and zero jump increments almost everywhere for the predictable jump compensator along the solution; these conditions are also sufficient. A zero generator alone implies only local martingale behavior. In the centered additive case, scaling the deterministic coefficients by $\epsilon$ gives the exact weighted mean-square perturbation of the normalized states from the unforced solutions with identical initial conditions $\epsilon^2\gamma\int_0^t\sum_n w_n B_n(s)^2ds$ whenever finite. For $0<\beta<\alpha/2<1$, subadditivity and the stable convolution estimate give a sufficient collective fractional-moment condition:
\begin{equation}
\sum_n w_n^\beta\left[\E I_n(0)^\beta+\left(D_\alpha\int_0^t|B_n(s)|^\alpha ds\right)^{2\beta/\alpha}\right]<\infty.
\end{equation}
No independence across modes is required. The bounded observable $1-e^{-\ell I}$, $\ell>0$, also admits local generator compensation. Centered compound Poisson noise with intensity $\epsilon^{-2}\lambda$ and marks $\epsilon J_r$ has characteristic exponent converging to $-\lambda u^2\E J_r^2/2$ when the marks have finite second moment; this does not imply convergence of arbitrary unbounded observables.
\subsection{Numerical and physical extensions}
For the adiabatic candidate $\rho_a=\omega^{-1/2}$ with $\kappa=1$, the residual is $\ddot\rho_a=3\omega^{-5/2}\dot\omega^2/4-\omega^{-3/2}\ddot\omega/2$. More generally, a residual $r=\ddot\rho+\omega^2\rho-\kappa/\rho^3$ produces $\dot I=-Pqr$ in the free deterministic oscillator. A linear Euler rotational jump multiplies the squared norm by $1+g^2z^2$, unlike the exact Marcus rotation. In a spatially flat expanding background, the substitution $q=a^{-3/2}y$ in the free scalar mode equation yields $\ddot y+(k^2/a^2+m^2-3\dot H/2-9H^2/4)y=0$, where $H=\dot a/a$. This is a prospective application, not a stochastic spacetime model. Likewise a formal quantum phase driver generated by an invariant with eigenvalues $\iota_j$ damps off-diagonal entries by $\exp[-tD_\alpha|g(\iota_j-\iota_k)|^\alpha]$; a rigorous quantum field extension is outside the present scope.

\section{Symplectic reduction and pathwise action--angle integrability}
The geometric interpretation can be sharpened without identifying stochastic conservation with autonomous Liouville integrability. Fix a realization of the common driver and a positive auxiliary solution. At each fixed time the transformation $(q_n,p_n)\mapsto(Q_n,P_n)$ is linear with determinant one. Consequently it preserves the canonical two-form, with the auxiliary coefficients held fixed. The same statement holds across a parametric jump of size $z$, whose physical map is $(q,p)\mapsto(q,p-cqz)$.
\begin{proposition}[Pathwise action--angle reduction]
For a finite collection of synchronized modes with positive invariants, define
\begin{equation}
 A_n=I_n/\sqrt{\kappa_n},\qquad Q_n=\sqrt{2A_n/\sqrt{\kappa_n}}\cos\vartheta_n,\qquad P_n=-\sqrt{2A_n\sqrt{\kappa_n}}\sin\vartheta_n.
\end{equation}
For a fixed auxiliary realization these coordinates are canonical, with $dQ_n\wedge dP_n=d\vartheta_n\wedge dA_n$. The actions are constant and the angles are obtained by quadrature. For the geometric Marcus model with deterministic auxiliary functions, the same actions are constant and the angles additionally undergo the prescribed Lévy translations.
\end{proposition}
\begin{proof}
Differentiating the displayed parametrization with respect to $A_n$ and $\vartheta_n$ gives the stated two-form. The transformed synchronized equations give $\dot A_n=0$ and $\dot\vartheta_n=\sqrt{\kappa_n}/\rho_n^2$. The Marcus chain rule gives the corresponding angular translation for the geometric model. Distinct actions have zero mutual Poisson brackets and their differentials are independent on the product of punctured modal planes. Their joint positive level sets are compact tori. The origin of each plane is excluded only from the angular chart, not from the original invariant formulation.
\end{proof}
This is a pathwise reduction of a nonautonomous stochastic system with prescribed auxiliary trajectories, not a claim of autonomous Liouville integrability of the full extended system. In particular the random canonical transformation is not differentiated as though its coefficients were deterministic.

\subsection{A quantitative obstruction to uniform torus mixing}
For the common symmetric stable driver, remove the deterministic angular drift and denote the resulting convolution semigroup on the torus by $T_t$. On a character $e_k(\vartheta)=\exp(i k\cdot\vartheta)$ its multiplier is $\exp(-tD_\alpha|k\cdot g|^\alpha)$. If $N\ge2$ and there are no nonzero integer resonances, at least two components of $g$ have irrational ratio. Integer approximation of that ratio produces nonzero $k_j$ with $|k_j\cdot g|\to0$. For each $t>0$ the operator norm of $T_t$ on the mean-zero subspace of $L^2$ of Haar probability is therefore exactly one: the Fourier multipliers are bounded by one and approach one along this sequence. Nevertheless $T_t f\to0$ in $L^2$ for every fixed mean-zero $f$, by dominated convergence of the squared Fourier coefficients. Thus weak equidistribution and strong convergence for square-integrable densities do not imply a uniform exponential mixing rate. This distinction is independent of the exact preservation of the actions.

\subsection{Position relative to earlier stochastic Ermakov results}
The synchronized cancellation and additive-noise mechanisms have precedents in \cite{cervantes2014,cervantes2015,cervantes2016}, and L\'evy-driven bounds were investigated in \cite{cervantes2024}. The present formulation emphasizes the combination of a positive matrix representation, the mode-uniform pathwise coercivity estimate for normalized homogeneous forcing in Theorem~\ref{thm:coercivity}, spectral field reconstruction, and the action--angle description of compatible stochastic dynamics. General symplecticity for Marcus Hamiltonian systems with L\'evy noise was established in \cite{wei2019}; stochastic Lie--Scheffers superposition rules were developed in \cite{lazaro2009}. The deterministic Lie-algebraic and projective Ermakov structures have close precedents in \cite{carinena2008}, including deterministic Pinney and Riccati superposition formulas. The common-driver stochastic projective rule below is the corresponding direct application of a shared symplectic propagator. The Fourier and symplectic arguments use standard mathematical structures; their inclusion clarifies the consequences for this model rather than asserting priority for those general techniques. The contribution is therefore a model-specific synthesis and extension, rather than a new general theorem of stochastic symplecticity or Lie superposition.

\section{Lie algebraic structure and coadjoint reduction}\label{sec:lie}
The synchronized parametric model admits a finite-dimensional Lie group description that is independent of the existence of moments of the driving process. In this section the mode index is suppressed, and all symplectic statements concern a fixed finite collection of modes. Write $J=\left(\begin{smallmatrix}0&1\\-1&0\end{smallmatrix}\right)$ and introduce the matrices
\begin{equation}
 E=\begin{pmatrix}0&1\\0&0\end{pmatrix},\quad F_-=\begin{pmatrix}0&0\\1&0\end{pmatrix},\quad H=\begin{pmatrix}1&0\\0&-1\end{pmatrix}.
\end{equation}
Here $F_-$ denotes a Lie algebra basis element, not the left limit of the fundamental matrix. Direct multiplication gives $[H,E]=2E$, $[H,F_-]=-2F_-$ and $[E,F_-]=H$. Thus the drift $A=E-\omega^2F_-$ and noise matrix $C=-cF_-$ belong to $\mathfrak{sl}(2,\R)=\mathfrak{sp}(2,\R)$. Indeed, for every real two-by-two matrix $B$, $B^{\mathsf T}J+JB=(\operatorname{tr}B)J$.
\begin{proposition}[Symplectic stochastic propagator]\label{prop:group}
Let $S$ solve $dS=AS\,dt+CS_{-}\,dL$ with $S(0)=\Id$, under the coefficient assumptions of the synchronized model. Then $S(t)\in Sp(2,\R)$ simultaneously for all finite times almost surely. The Marcus and It\^o formulations coincide for this linear noise vector field.
\end{proposition}
\begin{proof}
Since $C^2=0$, the jump flow is $\exp(zC)=\Id+zC$ and its determinant is one. The continuous Marcus correction is proportional to $C^2S$ and vanishes. Alternatively, the It\^o product rule for $S^{\mathsf T}JS$ gives first-order coefficients $A^{\mathsf T}J+JA$ and $C^{\mathsf T}J+JC$, both zero. The quadratic coefficient is $C^{\mathsf T}JC=-JC^2=0$, including the jump contribution. Hence $S^{\mathsf T}JS=J$. In two dimensions this identity is equivalent to $\det S=1$.
\end{proof}
The result also explains why the same noise realization must be used for the physical and auxiliary propagators. If $G_0$ is symmetric positive definite with determinant $\kappa$, the evolution $G=SG_0S^{\mathsf T}$ preserves both positivity and determinant. The matrix $K=GJ$ transforms by conjugation,
\begin{equation}\label{eq:coadjoint}
 K(t)=S(t)K(0)S(t)^{-1},\qquad K^2=-\kappa\Id.
\end{equation}
The second identity follows from the Cayley--Hamilton theorem since $\operatorname{tr}K=0$ and $\det K=\kappa$. The trace pairing identifies the adjoint and coadjoint representations of $\mathfrak{sl}(2,\R)$; consequently the positive auxiliary matrices describe a coadjoint orbit. The orbit is the positive sheet of the quadratic surface of fixed determinant, rather than the entire real level set of that determinant.

\subsection{Canonical realization of the Lie--Poisson bracket}
Introduce an auxiliary canonical pair $(\rho,\eta)$ with $\rho>0$ and fixed $\kappa>0$. With the convention $\{\rho,\eta\}=1$, set
\begin{equation}
 a=\rho^2,\qquad b=\rho\eta,\qquad d=\eta^2+\kappa/\rho^2.
\end{equation}
The canonical bracket $\{f,g\}=f_\rho g_\eta-f_\eta g_\rho$ gives
\begin{equation}\label{eq:liebracket}
 \{a,b\}=2a,\qquad \{b,d\}=2d,\qquad \{a,d\}=4b.
\end{equation}
For example, $\{b,d\}=2\eta^2+2\kappa/\rho^2$. The remaining brackets follow from antisymmetry. These relations define a Lie--Poisson bracket on the three coordinates. The quadratic function
\begin{equation}\label{eq:casimir}
 \mathcal C(a,b,d)=ad-b^2
\end{equation}
is a Casimir: $\{\mathcal C,a\}=-4ab+4ab=0$, $\{\mathcal C,b\}=2ad-2ad=0$, and $\{\mathcal C,d\}=4bd-4bd=0$. Its value in the canonical realization is $\kappa$. The inverse chart on the positive sheet is $\rho=\sqrt a$, $\eta=b/\sqrt a$, so the canonical realization is global on that sheet. In particular, the induced Poisson structure has rank two there.

The auxiliary Hamiltonians are $h_0=(d+\omega^2a)/2$ and $h_1=ca/2$. Their brackets with $(a,b,d)$ yield the Marcus system
\begin{align}
 da&=2b\,dt,\\
 db&=(d-\omega^2a)\,dt-ca\diamond dL,\\
 dd&=-2\omega^2b\,dt-2cb\diamond dL.
\end{align}
Here $dd$ denotes the differential of the coordinate $d$. The jump map of size $z$ is
\begin{equation}
 (a,b,d)\mapsto(a,b-cza,d-2czb+c^2z^2a).
\end{equation}
This follows by integrating the noise vector field with $a$ fixed, and is exactly the congruence action of $\Id+zC$. In particular, the quadratic jump term cannot be omitted from an It\^o equation for $d$. The Casimir is preserved by both the continuous Hamiltonian flow and this finite jump map. This gives a second derivation of the determinant constraint, including its behavior across jumps.

\subsection{The Ermakov invariant as a diagonal-action invariant}
The Casimir $\mathcal C$ and the Ermakov invariant are distinct. The former labels the auxiliary coadjoint orbit; the latter depends also on the physical state $Y=(q,p)^{\mathsf T}$. On the product of the physical plane and the positive orbit, consider the diagonal action $(Y,G)\mapsto(SY,SGS^{\mathsf T})$. The scalar
\begin{equation}\label{eq:diagonal}
 \mathcal I(Y,G)=\frac{\kappa}{2}Y^{\mathsf T}G^{-1}Y
 =\frac12(dq^2-2bqp+ap^2)
\end{equation}
is invariant under this action, since $(SGS^{\mathsf T})^{-1}=S^{-\mathsf T}G^{-1}S^{-1}$. Substitution of the canonical realization recovers $\mathcal I=((\rho p-\eta q)^2+\kappa q^2/\rho^2)/2$. This establishes the conservation law as a consequence of the simultaneous group action rather than identifying it incorrectly with the auxiliary Casimir.

\begin{proposition}[Classification of diagonal orbits]\label{prop:orbits}
For fixed $\kappa>0$, the diagonal $Sp(2,\R)$ orbits of pairs $(Y,G)$ with $G$ positive definite and $\det G=\kappa$ are classified by $\mathcal I\geq 0$.
\end{proposition}
\begin{proof}
The matrix $S_G=\kappa^{1/4}G^{-1/2}$ has determinant one and sends $G$ to $\sqrt\kappa\Id$. Its transformed physical state satisfies $|S_GY|^2=2\mathcal I/\sqrt\kappa$. The stabilizer of $\sqrt\kappa\Id$ inside $Sp(2,\R)$ is $SO(2)$, which acts transitively on each circle of fixed radius, including the degenerate radius-zero orbit. Hence two pairs with the same invariant can be mapped to the same representative; the converse follows from \eqref{eq:diagonal}.
\end{proof}
For finitely many modes the product group acts independently on each pair, and the modal invariants classify its diagonal orbits. Common stochastic forcing need not explore the whole product orbit: its actual reachable set depends on the drift and noise coefficients. The group classification is therefore not an ergodicity or controllability theorem.

\subsection{Commuting integrals and limits of stochastic integrability}
On the extended canonical plane with pairs $(q,p)$ and $(\rho,\eta)$, the synchronized Hamiltonians are
\begin{equation}
 H_0=\tfrac12(p^2+\omega^2q^2+\eta^2+\omega^2\rho^2+\kappa/\rho^2),\qquad H_1=\tfrac c2(q^2+\rho^2).
\end{equation}
The synchronized cancellation is equivalent to $\{\mathcal I,H_0\}=\{\mathcal I,H_1\}=0$. In fact the diagonal action generators are the quadratic physical Hamiltonians combined with their auxiliary realizations; the invariant commutes with each generator separately. The Marcus chain rule then gives exact conservation. For $N$ modes the $N$ modal invariants commute because their canonical variables are disjoint. Their differentials are independent wherever each physical state is nonzero, since the physical quadratic forms are positive definite. On the $4N$-dimensional extended phase space these $N$ commuting integrals alone do not establish Liouville integrability, which would require $2N$ independent commuting integrals in the autonomous setting. On the $2N$-dimensional physical phase space with a prescribed auxiliary realization, the earlier pathwise action--angle reduction does provide $N$ independent actions. This distinction prevents an unjustified extension of the finite-dimensional conservation result to the full stochastic field.

The Lie algebraic formulation uses standard symplectic and coadjoint constructions. Its role here is to make explicit the relation between the stochastic Pinney representation, the auxiliary Casimir, and the diagonal invariant, rather than to claim novelty for the general theory of Lie--Poisson reduction.

\section{Momentum maps, reduction and stochastic symmetry}\label{sec:momentum}
The extended phase space for one mode is $M=T^*\R\times T^*\R_{>0}$ with symplectic form $dq\wedge dp+d\rho\wedge d\eta$. We use $\iota_{X_h}\Omega=dh$ and $X_h f=\{f,h\}$. The diagonal group action of Section~\ref{sec:lie} is Hamiltonian. To exhibit its momentum map, introduce the total quadratic coordinates
\begin{equation}
 U=q^2+a,\qquad V=qp+b,\qquad W=p^2+d.
\end{equation}
The two canonical factors Poisson commute, so direct differentiation gives
\begin{equation}
 \{U,V\}=2U,\qquad \{V,W\}=2W,\qquad \{U,W\}=4V.
\end{equation}
For $B=\left(\begin{smallmatrix}v&u\\-w&-v\end{smallmatrix}\right)\in\mathfrak{sp}(2,\R)$ define
\begin{equation}
 \langle\mu,B\rangle=\tfrac12(wU+2vV+uW)
 =-\tfrac12\operatorname{tr}(J B (G+YY^{\mathsf T})).
\end{equation}
The physical Hamiltonian vector field is $BY$, and the auxiliary vector field induces $BG+GB^{\mathsf T}$ by the brackets in \eqref{eq:liebracket}. Thus this is a momentum map for the diagonal action. Its equivariance follows directly from the congruence transformation of $T=G+YY^{\mathsf T}$ and the identity $S^{\mathsf T}JS=J$. The sign convention in the trace formula is fixed by $-JB=\left(\begin{smallmatrix}w&v\\v&u\end{smallmatrix}\right)$.
\begin{proposition}[Momentum-map Casimir]\label{prop:totalcasimir}
The determinant of the total momentum matrix is $\det T=\kappa+2\mathcal I$. Under synchronized parametric forcing $T(t)=S(t)T(0)S(t)^{\mathsf T}$, and its determinant is preserved pathwise.
\end{proposition}
\begin{proof}
The matrix determinant lemma gives $\det(G+YY^{\mathsf T})=\det G(1+Y^{\mathsf T}G^{-1}Y)$. Equation~\eqref{eq:diagonal} yields the claimed identity. Both summands transform by the same congruence, and Proposition~\ref{prop:group} gives $\det S=1$. Equivalently $UW-V^2$ is a Casimir of the total quadratic bracket, as is checked by taking its bracket with each of $U,V,W$.
\end{proof}
This identifies the physical Ermakov invariant with a shifted Casimir of the total momentum map, rather than with the auxiliary Casimir alone. The momentum map itself is generally not constant: the time-dependent Hamiltonians are components of the momentum map and generate its coadjoint motion.

\subsection{Stochastic Noether principle and its scope}
For a finite-dimensional Hamiltonian Marcus equation with Hamiltonians $h_j(t)$, suppose a time-independent symmetry generator $f$ satisfies $\{f,h_j(t)\}=0$ for every driver and every time, including the drift. The ordinary chain rule of the canonical stochastic integral gives
\begin{equation}
 df=\{f,h_0\}dt+\sum_j\{f,h_j\}\diamond dL^j=0.
\end{equation}
At a jump the same conclusion follows by integrating the corresponding Hamiltonian vector field: the derivative of $f$ along the jump flow vanishes. This is the momentum conservation mechanism for a symmetry preserving every Hamiltonian, in the setting of stochastic Hamiltonian mechanics \cite{lazaro2008,marcus1981,kurtz1995}. In the synchronized model $\mathcal I$ commutes with every diagonal generator, hence its own Hamiltonian flow defines a common symmetry wherever that flow exists. The entire diagonal group, however, need not preserve the prescribed time-dependent Hamiltonians; equivariance of $\mu$ is not a claim of conservation of all its components.

\subsection{Regular momentum levels and reduction}
Fix a positive definite total matrix $T_*$ with determinant $\delta>\kappa$. Its stabilizer under congruence is conjugate to $SO(2)$. On the level $T=T_*$, the auxiliary matrix is determined by $G=T_*-YY^{\mathsf T}$. The determinant constraint becomes
\begin{equation}
 Y^{\mathsf T}T_*^{-1}Y=1-\kappa/\delta.
\end{equation}
Conversely every point of this ellipse yields a positive definite $G$, since the right-hand side lies strictly between zero and one. The stabilizer acts freely and transitively on the ellipse. The level is regular: variations along the diagonal group span the two-dimensional tangent to the fixed-determinant orbit of $T$, while a radial variation of the nonzero physical state with $G$ fixed changes $\det T$ to first order. Hence $d\mu$ has rank three. With $G_{T_*}=\{S\in Sp(2,\R):ST_*S^{\mathsf T}=T_*\}$, the Marsden--Weinstein quotient \cite{marsden1974} $\mu^{-1}(\mu_*)/G_{T_*}$ (where $\mu_*$ corresponds to $T_*$ under the trace pairing) is a single point, with its zero-dimensional symplectic structure. At $\delta=\kappa$ the level consists of $Y=0,G=T_*$, and regularity fails. These statements describe the geometry of momentum levels; they do not assert that the original stochastic evolution stays on a fixed momentum level. Its total matrix generally moves on a coadjoint orbit, so a dynamical reduction at fixed momentum would require additional symmetry hypotheses.

\subsection{Hyperbolic geometry of the auxiliary orbit}
Write $x=(a+d)/(2\sqrt\kappa)$, $y=(a-d)/(2\sqrt\kappa)$ and $z=b/\sqrt\kappa$. The positive auxiliary orbit satisfies
\begin{equation}
 x^2-y^2-z^2=1,\qquad x>0.
\end{equation}
It is therefore the upper hyperboloid, identified with $SL(2,\R)/SO(2)$ by congruence. A convenient global chart is $r=b/a$, $s=\sqrt\kappa/a>0$. In this chart
\begin{equation}
 G=\frac{\sqrt\kappa}{s}\begin{pmatrix}1&r\\r&r^2+s^2\end{pmatrix},\qquad
 d\rho\wedge d\eta=\frac{\sqrt\kappa}{2s^2}\,dr\wedge ds.
\end{equation}
Indeed $\eta=r\rho$ and $\rho^2=\sqrt\kappa/s$, which give the two-form directly. The invariant hyperbolic metric is $(dr^2+ds^2)/s^2$; its oriented area form is proportional to the auxiliary symplectic form. A noise jump of size $\ell$ acts by $(r,s)\mapsto(r-c\ell,s)$, a hyperbolic isometry. This representation describes the geometry of the auxiliary orbit without implying that its stochastic distribution has a finite invariant probability measure.

\subsection{Integrability and spectral scope}
For a prescribed auxiliary realization, the $N$ positive modal actions are independent commuting integrals on the physical product of punctured planes, and the angles are reconstructed by quadrature. On the full extended phase space the total momentum components do not commute in general, nor are they generally conserved. The auxiliary Casimir is fixed identically on the chosen leaf and is not an additional independent integral there. Consequently neither autonomous Liouville integrability nor superintegrability of the extended system follows from the momentum-map construction. For finite spectral truncations the preceding identities apply mode by mode, even with common forcing. An infinite-dimensional momentum map or symplectic quotient would require separate choices of topology, domains and convergence of the quadratic components; no such global reduction is asserted here.

\section{Stochastic Lax representation and spectral conservation}\label{sec:lax}
The congruence dynamics developed in Sections~\ref{sec:lie} and \ref{sec:momentum} admit an equivalent commutator representation. This is an isospectral formulation of the synchronized model, not an assertion that an arbitrary stochastic field equation is integrable. We suppress the modal index and use the convention $J=\left(\begin{smallmatrix}0&1\\-1&0\end{smallmatrix}\right)$. Let $S(0)=\Id$ and let $S$ solve the canonical matrix equation
\begin{equation}\label{eq:laxS}
 dS=A(t)S\,dt+C(t)S_-\diamond dL_t,
\quad A=\begin{pmatrix}0&1\\-\omega^2&0\end{pmatrix},\quad
 C=\begin{pmatrix}0&0\\-c&0\end{pmatrix}.
\end{equation}
The coefficients are deterministic and continuous on compact time intervals. Both belong to the symplectic Lie algebra, and $C^2=0$. Thus the canonical and It\^o formulations of this linear equation agree. At a jump of size $z$, the propagator is multiplied on the left by $\exp(zC)=\Id+zC$. No moment condition on $L$ is needed for the pathwise identities below.

\subsection{Congruence and commutator dynamics}
For any symmetric matrix $K_0$, define $K(t)=S(t)K_0S(t)^{\mathsf T}$ and $\mathcal L_K=KJ$. The symplectic identity $S^{\mathsf T}J=JS^{-1}$ implies
\begin{equation}\label{eq:laxsimilarity}
 \mathcal L_K(t)=S(t)\mathcal L_K(0)S(t)^{-1}.
\end{equation}
In particular, $K$ may be the auxiliary matrix $G$, the physical rank-one matrix $YY^{\mathsf T}$, or the total momentum matrix $T$. The canonical product rule and $B^{\mathsf T}J=-JB$ for $B=A,C$ give
\begin{align}
 dK&=(AK+KA^{\mathsf T})dt+(CK_-+K_-C^{\mathsf T})\diamond dL_t,\\
 d\mathcal L_K&=[A,\mathcal L_K]dt+[C,\mathcal L_{K,-}]\diamond dL_t.\label{eq:laxcomm}
\end{align}
At a jump the second equation means exactly
\begin{equation}\label{eq:laxjump}
 \mathcal L_K(t)=e^{zC}\mathcal L_K(t-)e^{-zC}.
\end{equation}
The canonical interpretation is essential: the ordinary It\^o equation for the commutator alone generally omits a quadratic term. Indeed, since $C^2=0$, expansion of the conjugation gives
\begin{equation}
 \Delta\mathcal L_K=z[C,\mathcal L_{K,-}]-z^2C\mathcal L_{K,-}C.
\end{equation}
For a Brownian component with variance rate $a_L$, the corresponding continuous It\^o correction is $-a_L C\mathcal L_K C\,dt$. The jump correction is $-C\mathcal L_{K,-}C(\Delta L)^2$ summed over jumps. These terms are locally well defined since the sum of squared jumps of a semimartingale on a compact interval is finite almost surely.

\begin{proposition}[Isospectral conservation]\label{prop:lax}
Under synchronized parametric forcing, the characteristic polynomial of $\mathcal L_K$ and every trace $\operatorname{tr}(\mathcal L_K^m)$, $m\ge1$, are conserved pathwise. For $K=T$, the Ermakov invariant is recovered from the second trace.
\end{proposition}
\begin{proof}
Equation~\eqref{eq:laxsimilarity} is a similarity transformation, hence preserves the characteristic polynomial and traces of powers, including across jumps. For a symmetric two-by-two matrix $K$, $\operatorname{tr}(KJ)=0$ and $\det(KJ)=\det K$. Cayley--Hamilton therefore gives
\begin{equation}
 \mathcal L_K^2=-(\det K)\Id,\qquad
 \operatorname{tr}(\mathcal L_K^2)=-2\det K.
\end{equation}
Using Proposition~\ref{prop:totalcasimir}, $\det T=\kappa+2\mathcal I$, we obtain
\begin{equation}\label{eq:laxI}
 \mathcal I=-\tfrac14\operatorname{tr}(\mathcal L_T^2)-\tfrac12\kappa.
\end{equation}
This proves the claim without taking expectations or assuming integrability of the trace.
\end{proof}
For positive $G$ and $T$, the respective eigenvalues are $\pm i\sqrt\kappa$ and $\pm i\sqrt{\kappa+2\mathcal I}$. The auxiliary spectrum is fixed by the chosen leaf, whereas the total spectrum distinguishes the diagonal orbits of Proposition~\ref{prop:orbits}. Higher traces of a single two-by-two Lax matrix do not furnish additional independent integrals.

\subsection{A polynomial family and the scope of integrability}
A real parameter $\lambda$ defines a simultaneous Lax family $\mathcal L(\lambda)=(G+\lambda YY^{\mathsf T})J$. Each member satisfies \eqref{eq:laxcomm} with the same coefficients. The determinant lemma gives the spectral curve
\begin{equation}
 \det(\xi\Id-\mathcal L(\lambda))=\xi^2+\kappa+2\lambda\mathcal I.
\end{equation}
This polynomial family encodes the two previously identified invariants, not an infinite hierarchy of independent commuting Hamiltonians. On the fixed auxiliary leaf only $\mathcal I$ varies. In particular, a Lax representation by itself does not establish autonomous Liouville integrability of the four-dimensional extended phase space. The prescribed time-dependent Hamiltonians and the random clock must be distinguished from an autonomous commuting hierarchy. The pathwise action--angle reduction established earlier is the precise integrability statement used here.

\subsection{Finite spectral truncations and an infinite-dimensional qualification}
For $N$ uncoupled field modes define the block matrices $\mathcal L^{(N)}=\operatorname{diag}(\mathcal L_{T_1},\ldots,\mathcal L_{T_N})$, with block diagonal coefficients $A^{(N)},C^{(N)}$. Equation~\eqref{eq:laxcomm} holds blockwise for the common driver, and the characteristic polynomial is
\begin{equation}
 \det(\xi\Id_{2N}-\mathcal L^{(N)})=\prod_{n=1}^N(\xi^2+\kappa_n+2I_n).
\end{equation}
The unlabelled spectrum determines a multiset of modal Casimirs, not their assignment to spatial eigenfunctions. The labelled blocks recover each $I_n$. The weighted trace identity is
\begin{equation}
 \sum_{n=1}^N w_n I_n=-\tfrac14\sum_{n=1}^N w_n\operatorname{tr}(\mathcal L_{T_n}^2-\mathcal L_{G_n}^2).
\end{equation}
If the initial weighted invariant series converges, the right-hand side has an absolutely convergent scalar limit, since each trace difference equals $-4I_n$. This does not assert that either infinite block matrix is trace class, or that an infinite-dimensional similarity transformation is bounded. Such operator statements require additional domain and spectral estimates. The scalar identity remains valid under the field existence assumptions of the preceding spectral analysis.

Finally, the determinant-preserving discrete propagators used in Section~\ref{sec:numerics} induce exact discrete conjugations of each Lax block in exact arithmetic. This supplies an algebraic explanation for preservation of the characteristic polynomial by those updates. It does not remove the floating-point conditioning limitations discussed in that section, nor does it constitute a new numerical experiment.

\section{Stochastic Lie systems and projective superposition}\label{sec:superposition}
The synchronized oscillator admits a finite-dimensional Lie-system description. This section uses the same canonical stochastic equation as \eqref{eq:laxS}; it does not introduce a new noise model. The linear vector fields $X_B(Y)=BY$, with $B\in\mathfrak{sl}(2,\R)$, span a finite-dimensional Lie algebra (with the opposite matrix bracket under the usual vector-field convention). The drift and noise fields belong to this algebra. Their common propagator therefore supplies a pathwise superposition rule, independently of the existence of moments of the driver.

\begin{proposition}[Synchronized superposition and projective reduction]\label{prop:superposition}
Let $Y_1=(u,r)^{\mathsf T}$ and $Y_2=(v,s)^{\mathsf T}$ be two solutions of the synchronized linear oscillator with linearly independent initial states. Then every solution driven by the same realization has the representation
\begin{equation}
 Y(t)=\alpha Y_1(t)+\beta Y_2(t),\qquad
 (\alpha,\beta)^{\mathsf T}=F(0)^{-1}Y(0),\quad F=(Y_1,Y_2).
\end{equation}
On any interval where $q\ne0$, the projective coordinate $x=p/q$ satisfies
\begin{equation}\label{eq:riccati18}
 dx=-(x^2+\omega^2)dt-c\,dL_t.
\end{equation}
For four distinct projective initial states, their cross ratio is preserved under the common stochastic evolution, interpreted on the real projective line.
\end{proposition}
\begin{proof}
The fundamental matrix is $F(t)=S(t)F(0)$, with $\det S=1$. Linearity and uniqueness give the superposition rule. Since $q$ is continuous and of finite variation, the quotient rule on the chart $q\ne0$ gives $dx=q^{-1}dp-pq^{-2}dq$, yielding \eqref{eq:riccati18} without quadratic-variation terms. A jump translates $x$ by $-c\Delta L$. Writing $S=(S_{ij})$, the projective evolution is
\begin{equation}
 x(t)=\frac{S_{21}+S_{22}x(0)}{S_{11}+S_{12}x(0)}.
\end{equation}
For finite coordinates with nonzero denominators, the difference of two transformed coordinates equals their initial difference divided by the product of their denominators, since $\det S=1$. Hence the factors cancel in
\begin{equation}
 \frac{(x-x_1)(x_2-x_3)}{(x-x_3)(x_2-x_1)}.
\end{equation}
The identity extends to the projective line by homogeneous coordinates, including passages through infinity. Distinct initial lines remain distinct by invertibility of $S$.
\end{proof}

The cross-ratio identity is the common-driver realization of the classical projective Riccati superposition rule (cf. \cite{carinena2008,lazaro2009}): three distinct particular solutions determine the fourth from a constant fixed by its initial condition. It requires a common driver and common coefficients. Independent realizations do not in general share the same projective transformation. A zero of $q$ is a chart singularity rather than a singularity of the linear solution. The positive Pinney representation established earlier is a second, nonlinear construction from the same fundamental matrix; it remains regular at such chart transitions.

\subsection{Compatibility of linear canonical perturbations}
For a general common linear Marcus perturbation with matrix $B(t)$, the infinitesimal symplectic condition is $B^{\mathsf T}J+JB=0$, equivalent in dimension two to $\operatorname{tr}B=0$. Its jump map $\exp(zB)$ is symplectic for every real $z$. If $Y$ and $G$ are transported by the same resulting symplectic propagator, the determinant of $G$ and $Y^{\mathsf T}G^{-1}Y$ are preserved by congruence. This algebraic statement is broader than the physical oscillator model: retaining the kinematic equation $dq=p\,dt$ for every initial state requires the first row of the noise matrix to vanish. Together with the trace condition this gives $B=\left(\begin{smallmatrix}0&0\\b&0\end{smallmatrix}\right)$, precisely the parametric shear class. General canonical noise need not preserve that kinematic relation or the original Pinney differential equation. For the scalar field, these arguments apply mode by mode, with collective conclusions subject to the existence and summability hypotheses already stated. No additional independent commuting integrals or general nonlinear field superposition principle are implied.

\section{Conclusions}
A constructive stochastic Pinney representation connects linear fundamental matrix evolution with positive auxiliary functions and exact pathwise conservation under synchronized parametric forcing. Complementary conservation mechanisms arise from compensated martingales under finite-variance additive forcing and orthogonal Marcus transformations. Fractional observables extend statistical analysis to infinite-variance stable processes. Modal conservation extends to collective spectral invariants under explicit existence and summability assumptions. In the homogeneous synchronized model, a pathwise momentum shear establishes mode-uniform energy equivalence for a particular reference-energy normalization and provides uniform-in-time convergence of spectral truncations without moment assumptions. Angular diffusion, entropy production and selective intermodal decorrelation coexist with exact geometric conservation. The Lie--Poisson formulation distinguishes the auxiliary Casimir from the diagonal-action invariant and classifies the joint positive auxiliary and physical orbits. The momentum-map formulation identifies a shifted total Casimir, clarifies the scope of stochastic Noether conservation, and exhibits the hyperbolic geometry of the auxiliary orbit. The stochastic Lax formulation expresses these conservation laws through similarity transformations, with a weighted trace identity for summable modal invariants. The projective Lie-system description yields a common-driver cross-ratio invariant and identifies the linear canonical noise class compatible with the original kinematics. The numerical experiments illustrate these distinctions while identifying conditioning limitations. Overall, stochastic Ermakov conservation depends on compatibility between stochastic coupling and invariant geometry, not solely on the statistical properties of the driver.
\section*{Declarations}
\noindent\textbf{Funding.} This research received no specific grant or financial support from any funding agency in the public, commercial, or not-for-profit sectors.

\noindent\textbf{Conflict of interest.} The author declares that there are no conflicts of interest related to the research, authorship, or publication of this article.

\noindent\textbf{Author contributions.} Ernesto Cervantes López is the sole author of this manuscript.

\noindent\textbf{Originality.} The author declares that this manuscript presents original research.

\noindent\textbf{Institutional disclaimer.} The views, findings, mathematical formulations, interpretations, and conclusions presented in this article are solely those of the author and do not necessarily reflect the official position, policies, or views of the National Institute of Statistics and Geography (INEGI), Mexico. This work does not constitute an official publication of INEGI.

\noindent\textbf{Data and code availability.} The numerical experiments use synthetic stochastic trajectories
instead of external datasets. Simulation scripts, numerical summaries, and code for generating figures can be requested if needed..
\begin{singlespace}

\end{singlespace}
\end{document}